\documentclass[a4paper,11pt]{article}
\pdfoutput=1
\usepackage[utf8]{inputenc}
\usepackage[T1]{fontenc}
\usepackage[english]{babel}
\usepackage[colorlinks=true
,urlcolor=blue
,anchorcolor=blue
,citecolor=blue
,filecolor=blue
,linkcolor=blue
,menucolor=blue
,linktocpage=true
,pdfproducer=medialab
,pdfa=true
]{hyperref}
\usepackage{amsmath,amsthm,amsbsy,amssymb,amsfonts,graphicx,mathrsfs,bm,cite,color,accents}
\usepackage{marvosym}
\usepackage{xcolor}
\usepackage{tablefootnote}
\usepackage{nicefrac}
\usepackage{tikz}
\usetikzlibrary{matrix, trees}
\usepackage{diagbox}
\usepackage{enumitem}
\setlist[enumerate,1]{label=\arabic*), ref=\arabic*}
\setlist[enumerate,2]{label=\alph*), ref=\theenumi.\alph*}

\tikzset{
  btree/.style={
    level distance=2.2em,
    sibling distance=1.3em,
    level 1/.style={sibling distance=2em},
    level 2/.style={sibling distance=2em},
    level 3/.style={sibling distance=2em},
    inode/.style={circle, fill=black, inner sep=1.4pt, minimum size=0pt},
    leaf/.style={draw, rectangle, minimum size=1.15em, inner sep=1pt, fill=white, font=\footnotesize},
    toplabel/.style={above=0.8em, inner sep=1pt},
  },
  pics/tree1/.style={code={
    \node[inode] (r) {}
      child { node[inode] {}
        child { node[inode] {}
          child { node[leaf] {$i$} }
          child { node[leaf] {$j$} }
        }
        child { node[leaf] {$k$} }
      }
      child { node[leaf] {$l$} };
    \node[toplabel] at (r) {$\la\la\la i j \ra k \ra l \ra$};
  }},
  pics/tree2/.style={code={
    \node[inode] (r) {}
      child { node[inode] {}
        child { node[leaf] {$k$} }
        child { node[inode] {}
          child { node[leaf] {$i$} }
          child { node[leaf] {$j$} }
        }
      }
      child { node[leaf] {$l$} };
    \node[toplabel] at (r) {$\la\la k \la i j \ra\ra l \ra$};
  }},
  pics/tree3/.style={code={
    \begin{scope}[level 1/.style={sibling distance=4em}]
      \node[inode] (r) {}
        child { node[inode] {}
          child { node[leaf] {$i$} }
          child { node[leaf] {$j$} }
        }
        child { node[inode] {}
          child { node[leaf] {$k$} }
          child { node[leaf] {$l$} }
        };
      \node[toplabel] at (r) {$\la\la i j \ra \la k l \ra\ra$};
    \end{scope}
  }},
  pics/tree4/.style={code={
    \node[inode] (r) {}
      child { node[leaf] {$l$} }
      child { node[inode] {}
        child { node[inode] {}
          child { node[leaf] {$i$} }
          child { node[leaf] {$j$} }
        }
        child { node[leaf] {$k$} }
      };
    \node[toplabel] at (r) {$\la l \la\la i j \ra k \ra\ra$};
  }},
  pics/tree5/.style={code={
    \node[inode] (r) {}
      child { node[leaf] {$l$} }
      child { node[inode] {}
        child { node[leaf] {$k$} }
        child { node[inode] {}
          child { node[leaf] {$i$} }
          child { node[leaf] {$j$} }
        }
      };
    \node[toplabel] at (r) {$\la l \la k \la i j\ra\ra\ra$};
  }},
}

\newcommand{\nn}{\nonumber}
\newcommand{\rank}{\mathrm{rank}}
\newcommand{\dd}{\mathrm{d}}

\newcommand{\Cc}{\mathcal{C}}

\newcommand{\Ec}{\cE}

\newcommand{\Ic}{\mathcal{I}}
\newcommand{\Jc}{\mathcal{J}}
\newcommand{\Kc}{\mathcal{K}}
\newcommand{\Lc}{\mathcal{L}}

\newcommand{\alphaL}{\underline{\alpha}}
\newcommand{\alphaR}{\overline{\alpha}}
\newcommand{\betaL}{\underline{\beta}}
\newcommand{\betaR}{\overline{\beta}}

\newcommand{\la}{\langle}
\newcommand{\ra}{\rangle}

\newcommand{\cE}{\mathcal{E}}

\newcommand{\GS}{\mathrm{G_{S}}}

\newcommand{\Omegat}{\text{\Large\Leo}}

\newcommand{\Rm}[1][]{R^{(-)#1}}
\newcommand{\Rp}[1][]{R^{(+)#1}}
\newcommand{\Ht}{\widetilde{H}}
\newcommand{\ul}[1]{\underline{#1}}

\newcommand{\alignedintertext}[1]{%
  \noalign{%
    \vskip\belowdisplayshortskip
    \vtop{\hsize=\linewidth#1\par
    \expandafter}%
    \expandafter\prevdepth\the\prevdepth
  }%
}

\allowdisplaybreaks

\numberwithin{equation}{section}

\begin{document}
\hypersetup{pageanchor=false}
\begin{titlepage}
	\renewcommand{\thefootnote}{\fnsymbol{footnote}}

	\vspace*{1.0cm}

	\begin{center}
	    \LARGE\textbf{$\alpha'$-Bootstrap II: The bosonic and heterotic string\\at eight derivatives}
	\end{center}

	\vspace{1.0cm}

    \vspace{1.0cm}

	\centerline{
		{Falk Hassler}%
		\footnote{E-mail address: falk.hassler@uwr.edu.pl}
		and
		{Luca Scala}%
		\footnote{E-mail address: luca.scala@uwr.edu.pl}
	}

	\begin{center}
		${}^\ast {}^\dagger${\it University of Wroc\l{}aw, Faculty of Physics and Astronomy,}\\
		{\it Maksa Borna 9, 50-204 Wrocław, Poland}
	\end{center}

	\begin{abstract}
In a recent work \cite{Gitsis:2026ufz}, we proposed a new framework for the computation of $\alpha'$ corrections in string theory. The method, called \emph{$\alpha'$-bootstrap}, relies on an extended version of double field theory. It is highly efficient from a computational point of view, due to its iterative nature that is easy to implement on a computer. Here we optimize the prescription and push the computations up to order $\alpha'^3$. Leaving aside the $\zeta(3)$-corrections, we find all corrections in the $a$ and $b$ towers up to this order and match them to the results for the bosonic and heterotic string in the literature.
	\end{abstract}

	\thispagestyle{empty}
\end{titlepage}
\hypersetup{pageanchor=true}

\setcounter{footnote}{0}

\newpage

\hrule

\tableofcontents
\vspace{2em}
\hrule

\section{Introduction}\label{sec:intro}
Working towards a consistent theory of Quantum Gravity is a major goal in modern theoretical physics. Aside from being an essential cornerstone for the development of new physics beyond the standard model and general relativity, it also represents a deep conceptual challenge in our understanding of the universe. A large number of proposals were formulated in the last decades, trying to address this long-standing problem. Among those, string theory is one of the main contenders, incorporating in a natural way gravitational degrees of freedom along with the gauge interactions in a theory that is amenable to quantization.

However, working with the full string theory is extremely complicated even with modern computer algebra techniques and the support of artificial intelligence. For this reason the standard  approach is to consider a low-energy effective approximation describing only the massless modes of the theory. Then one considers stringy and loop corrections to this effective description. These corrections are organized in terms of an expansion in two parameters: the inverse string tension $\alpha'$ (corresponding to the deviation from a point particle) and the string coupling $g_s$ (corresponding to loop corrections). In this paper we will focus on the former, restricting our discussion to the bosonic NS-NS sector common to all the different families of string theories.

These corrections are crucial for a wide range of topics, going from the AdS/CFT correspondence \cite{Gubser:1998nz, Buchel:2004di, Chester:2019jas} to black hole thermodynamics \cite{CALLAN1989673, Sen:2005wa, Mohaupt:2005jd}. However, they are not easy to compute. They require working with complicated string scattering amplitudes, and for a long time little was known beyond the leading orders. In the last few decades new ideas to circumvent this issue were proposed. A very successful one relies on the compatibility of the perturbative expansion with T-duality. Inspired by a procedure outlined by Bergshoeff and de Roo (BdR) for the heterotic string in \cite{Bergshoeff:1988nn,Bergshoeff:1989de}, and generalized (gBdR) via a bi-parametric formalism to all the families of string theory in \cite{Baron:2018lve,Baron:2020xel,Baron:2026uou,Lescano:2026oot}, the $\alpha'$-bootstrap we formulated in \cite{Gitsis:2026ufz} follows this path by making the O($d$, $d$) symmetry that underlies T-duality manifest. As in the gBdR identification, all the equations we develop in our framework are parametrized by two coefficients, $a$ and $b$, distinguishing between different chiral and non-chiral theories according to table \ref{Table2}. However, compared with other approaches, such as those considered in \cite{Garousi:2019cdn,Garousi:2019mca,Garousi:2020lof,Gholian:2023kjj,Garousi:2023kxw,Garousi:2024rzh,Ameri:2025bei,Pahlavan:2026drq,Hronek:2021nqk,Hronek:2022dyr,Wulff:2024ips,Baron:2018lve,Baron:2020xel,Baron:2026uou,Lescano:2026oot}, it has some noteworthy advantages:
\begin{enumerate}
    \item It allows us to write very efficient iterative expressions to compute the $a$ and $b$ towers of corrections. These expressions are easy to implement in a computer algebra system;
    \item It is flexible and amenable to generalizations, allowing for the construction of new deformations of DFT that are compatible with T-duality;
    \item It has a clear geometric interpretation in terms of duality covariant curvatures which arise from a refined \cite{Hassler:2024yis,Gitsis:2024gfb} Pol\'a\v{c}ek-construction \cite{Polacek:2013nla}.
    \item It allows us to simplify the action by applying field redefinitions and by removing boundary terms before a full derivative-expansion is performed, resulting in very simple expressions even at high orders instead of hundreds or even thousands of terms.
\end{enumerate}

\begin{table}[t]
\centering
    \begin{tabular}{c|c|c|c|c}
        \diagbox[width=8.5em,height=2em]{params.}{theory} & Bosonic & Heterotic & HSZ theory & Type II \\
        \hline
        $a$ & $-\alpha'$ & $-\alpha'$ & $-\alpha'$ & 0 \\
        $b$ & $-\alpha'$ & $\phantom{-}0$ & $\phantom{-}\alpha'$ & 0
    \end{tabular}
    \caption{Values of the $a$ and $b$ parameters for relevant theories.}\label{Table2}
\end{table}

In the present work we optimize the construction from \cite{Gitsis:2026ufz}, and  thereby facilitate its evaluation at the next order. In doing so, we are able to obtain all the contributions to the order $\alpha'^3$ up to the $\zeta(3)$ terms. Compared to the benchmark results of Garousi and collaborators, which provide the current standard reference for the NS-NS sector corrections with hundreds of terms, or even the gBdR identification with 9688 terms at order $\alpha'^3$ for the heterotic results alone \cite{Lescano:2026oot}, we are left with a very simple expression which mimics the original result of Bergshoeff and de Roo.

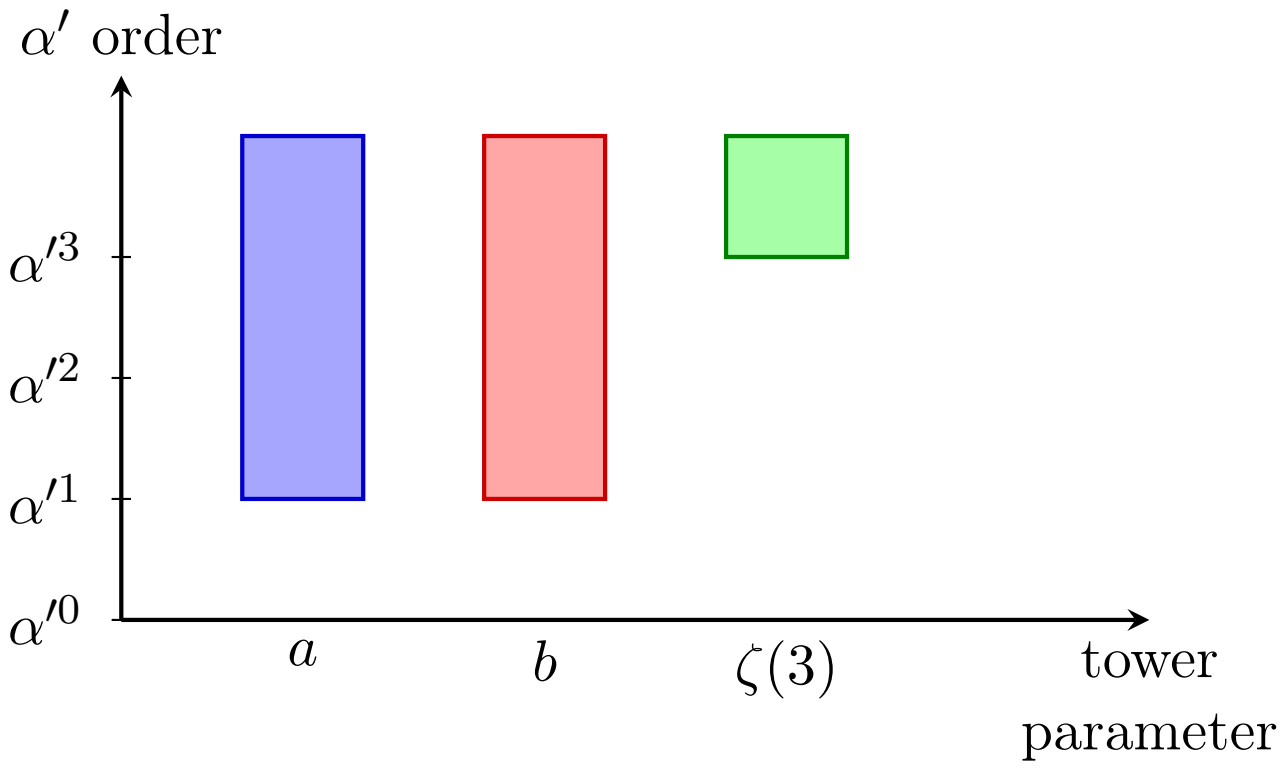
\begin{figure}[bhtp]
    \centering
    \begin{tikzpicture}[scale=0.8, >=stealth]
    
    \draw[->, thick] (0,0) -- (0,4.5)
        node[above] {$\alpha'$ order};
    \draw[->, thick] (0,0) -- (8.5,0)
        node[below, align=center] {tower \\ parameter};
    
    \foreach \y/\n in {0/0,1/1,2/2,3/3}{
        \draw (-0.08,\y) -- (0.08,\y);
        \node[left] at (-0.15,\y) {$\alpha'^{\n}$};
    }
    
    \fill[blue!35] (1,1) rectangle (2,4);
    \draw[blue!80!black, thick] (1,1) rectangle (2,4);
    \node[below] at (1.5,0) {$a$};
    
    \fill[red!35] (3,1) rectangle (4,4);
    \draw[red!80!black, thick] (3,1) rectangle (4,4);
    \node[below] at (3.5,0) {$b$};
    
    \fill[green!35] (5,3) rectangle (6,4);
    \draw[green!50!black, thick] (5,3) rectangle (6,4);
    \node[below] at (5.5,0) {$\zeta(3)$};
    \end{tikzpicture}   

\caption{The leading towers of corrections to different string theories. In \textcolor{blue!80!black}{blue} the one captured by the original BdR identification. In \textcolor{blue!80!black}{blue} and \textcolor{red!80!black}{red} the ones captured by the gBdR identification and the $\alpha'$-bootstrap. In \textcolor{green!50!black}{green} the first ones that are still not captured by these methods.}\label{fig:towers}
\end{figure}

Up to field redefinitions and total derivatives, it reads
\begin{equation}\label{eq:finalaction}
    \Lc \simeq R + 4 \nabla_i \phi \nabla^i \phi - \tfrac1{12} \widetilde{H}_{ijk} \widetilde{H}^{ijk} + \Lc_a + \Lc_b + \mathcal{O}(\alpha'^4)
\end{equation}
with
\begin{align}\label{eq:finalactiona}
    \Lc_a = {}& - \tfrac{a}8 R^{(-)}_{ijkl} R^{(-)ijkl}\nn\\
    & + \tfrac{a b}{96} \Big( 3 R^{(-)}_{ijkl} R^{(+)ij}{}_{mn} R^{(+)klmn} - 4 R^{(+)}_{ijkl} R^{(+)i}{}_m{}^k{}_n R^{(+)jmln} \Big) \nn\\
    & + \tfrac{a^3}{64} \Big( 3\, T^{(-)}_{ijkl} T^{(-)ijkl} + T^{(-)}_{ij} T^{(-)ij} \Big)\nn\\
    & + \tfrac{a^2 b}{64} \Big[ P^{(-)}_{ijkl} P^{(+)ijkl} - 2 P^{(-)}_{ikjl} P^{(+)ijkl} \nn\\
    & \quad - 6\, T^{(-)}_{ijkl} T^{(+)ijkl} + 2\, T^{(-)}_{ij} T^{(+)ij} - R^{(-)}_{ijkl} R^{(-)kl}{}_{mn} P^{(+)ijmn} \\
    & \quad + \tfrac32 T^{(-)ijkl} \big( R^{(-)}_{klmn} R^{(-)mn}{}_{ij} - 4 R^{(-)}_{kmin} R^{(-)}_l{}^m{}_j{}^n \big) \nn\\
    & \quad - R^{(+)}_{ijkr} R^{(+)}_{mnl}{}^r \big( R^{(+)ijk}{}_s R^{(+)mnls} - R^{(+)ijl}{}_s R^{(+)mnks} \big) \nn\\
    & \quad + \widetilde{H}^{ijk} \big( R^{(-)}_{jk}{}^{pq} R^{(+)l}{}_i{}^{mn} + R^{(-)l}{}_i{}^{pq} R^{(+)}_{jk}{}^{mn} \big) \Rp_{pq\ul{mn};l} \nn\\
    & \quad + 2 \widetilde{H}^{ijk} \big( R^{(-)}_{kl}{}^{pq} R^{(+)}_j{}^{lmn} \Rp_{pq\ul{mn};i} - R^{(+)}_{jk}{}^{mr} R^{(+)pq}{}_m{}^s \Rp_{pq\ul{rs};i} \big) \Big]\,. \nn
\end{align}
Here $R^{(\pm)}_{ijkl}$ are the curvatures of the two connections $\nabla^{(\pm)}$ with torsion $\pm \widetilde{H}_{ijk}$. Derivatives with $\nabla^{(-)}$ are abbreviated by $V_{j;i} = \nabla^{(-)}_i V_j$ and $V_{k;ji} = \nabla^{(-)}_i \nabla^{(-)}_j V_k$. If, instead, we act with $\nabla^{(+)}$ on an index, we underline it: $V_{\ul{j};i} = \nabla^{(+)}_i V_j$. For example, we have
\begin{equation}\label{eq:underline}
    \Rp_{kl\ul{mn};i} = \nabla_i \Rp_{klmn} - \tfrac12 \Ht_{ik}{}^p \Rp_{plmn} - \tfrac12 \Ht_{il}{}^p \Rp_{kpmn} + \tfrac12 \Ht_{im}{}^p \Rp_{klpn} + \tfrac12 \Ht_{in}{}^p \Rp_{klmp}\,.
\end{equation}
Without a derivative, no index is underlined. Following Bergshoeff and de Roo \cite{Bergshoeff:1989de}, we abbreviate
\begin{equation}\label{eq:defPT}
    P^{(\pm)}_{ijkl} = R^{(\pm)}_{ij}{}^{mn} R^{(\pm)}_{klmn}\,, \qquad
    T^{(\pm)}_{ijkl} = P^{(\pm)}_{[ijkl]}\,, \qquad \text{and} \qquad
    T^{(\pm)}_{ij} = P^{(\pm)}_{ik}{}^k{}_j\,.
\end{equation}
Moreover, $\widetilde{H}_{ijk}$ is the $H$-flux twisted by the Chern-Simons three-forms $\Omega^{(\pm)}_{ijk}$ of the two connections. It is defined recursively by
\begin{equation}\label{eq:finalHt}
    \widetilde{H}_{ijk} = H_{ijk} - \tfrac{3 a}2 \Omega^{(-)}_{ijk} + \tfrac{3 b}2 \Omega^{(+)}_{ijk}\,,
    \qquad \text{and satisfies} \qquad
    4 \nabla_{[i} \widetilde{H}_{jkl]} = \tfrac32 \big( a T^{(-)}_{ijkl} - b T^{(+)}_{ijkl} \big)\,.
\end{equation}
Finally, $\Lc_b$ follows from $\Lc_a$ after the parity flip
\begin{equation}\label{eq:mirror}
    a \leftrightarrow b\,, \qquad \widetilde{H}_{ijk} \rightarrow - \widetilde{H}_{ijk}\,, \qquad R^{(-)}_{ijkl} \leftrightarrow R^{(+)}_{ijkl}\,, \qquad \text{and} \qquad \nabla^{(-)} \leftrightarrow \nabla^{(+)}\,.
\end{equation}
The last replacement exchanges underlined and normal indices on all differentiated tensors.
For the heterotic string, where $b=0$, only the first and the third contributions to $\Lc_a$ remain, and we immediately recover the result of \cite{Bergshoeff:1989de}.
This action matches the results known from the literature for both the bosonic and heterotic string, and is found to be complete up to the $\zeta(3)$ corrections which appear first at this order. Obtaining the latter is a different problem. For some time it was deemed to be impossible due to no-go theorems \cite{Hronek:2020xxi,Hsia:2024kpi}, while a recent brute force Noether analysis gives new hope\footnote{We are grateful to Yuho Sakatani who shared with us his unpublished results. Later, also the paper \cite{Hohm:2026bwl} appeared which confirms his findings.}. This situation is depicted in figure \ref{fig:towers}, where we compare the towers of corrections that can be obtained through BdR, gBdR and the $\alpha'$-bootstrap procedure.

Our presentation is structured in the following way: We start in section \ref{sec:bootstrap} with recasting all the essential formulas we developed in \cite{Gitsis:2026ufz} in a more explicit form, better suited for the implementation in computer algebra systems. This section will end with the complete expansion procedure for the all-order action we presented in our previous work. It is the fundamental object in our discussion and it will allow us to obtain all the higher-derivative corrections on an order-by-order basis. Section \ref{sec:comparison} will start with the expanded action up to $\alpha'^3$. To facilitate the comparison with the existing results in the literature, we adapt a procedure to remove all the redundancies from a given Lagrangian (Bianchi identities, integration by parts and field redefinitions). This method builds on the work of \cite{Garousi:2019cdn} and it is extended here to the more complicated Bianchi identities which arise from the $\alpha'$-bootstrap. Already at this point we find a perfect match. Still, in section~\ref{sec:simpleaction} our action is further simplified such that it finally takes the compact form above. In section~\ref{sec:conclusions}, we summarize the main conceptual and concrete results of this work, and highlight some of the many possible directions of research stemming from our fertile new framework.

\section{\texorpdfstring{$\alpha'$}{α'}-Bootstrap}\label{sec:bootstrap}
Building on previous work \cite{Hassler:2024yis,Gitsis:2024gfb,Gitsis:2025clo}, one of the main observations we made in \cite{Gitsis:2026ufz} is that the $\alpha'$-corrections for bosonic and heterotic strings can be bootstrapped from the action
\begin{align}\label{eqn:action}
        S = \int \dd^d x \sqrt{-g} e^{-2 \phi} \Bigl( & R + 4 \nabla_i \phi \nabla^i \phi - \tfrac1{12} \widehat{H}_{ijk} \widehat{H}^{ijk} - \tfrac14 F_{ij}{}^\alpha F^{ij\beta} h_{\alpha\beta} + \tfrac18 D_i h_{\alpha\beta} D^i h^{\alpha\beta} \nn\\ 
        &-\tfrac1{12} f_{\alpha\beta\gamma} f_{\delta\epsilon\lambda} h^{\alpha\delta} h^{\beta\epsilon} h^{\gamma\lambda} - \tfrac1{4} f_{\alpha\gamma}{}^\delta f_{\beta\delta}{}^\gamma h^{\alpha\beta}
        \Bigr)\,.
\end{align}
At a first glance, this action looks similar to a gauged supergravity which arises after a suitable compactification procedure \cite{Geissbuhler:2011mx,Aldazabal:2011nj,Grana:2012rr,Geissbuhler:2013uka}. However, it is important to note that we are not dealing with any compactification here. Rather, this action incorporates two new fields besides the metric, the $B$-field and the dilaton. These fields are a non-Abelian gauge connection $A_i{}^\alpha$ for a gauge group $\GS$, the so called generalized structure group \cite{Gitsis:2024gfb}, with corresponding field strength
\begin{equation}
    F_{ij}{}^\alpha = 2 \partial_{[i} A_{j]}^\alpha + A_i^\beta A_j^\gamma f_{\beta\gamma}{}^\alpha\,,\label{eq:Fijalpha}
\end{equation}
and a field $h^{\alpha\beta}$ which is valued in the coset O($p,q$)/O($p$)$\times$O($q$). Here $p$ and $q$ represent the number of positive and negative eigenvalues of the non-degenerate pairing $\kappa_{\alpha\beta}$ that is used to raise/lower Greek indices. Like a metric, $h_{\alpha\beta}$ can be written in terms of an unconstrained O($p,q$) element $\Pi^{\alpha\beta}$ as
\begin{equation}
    h_{\alpha\beta} = \Pi^\gamma{}_\alpha \widetilde{\kappa}_{\gamma\delta} \Pi^\delta{}_\beta \,,\label{eq:hdef}
\end{equation}
where $\widetilde{\kappa}_{\alpha\beta}$ is invariant only under the subgroup O($p$)$\times$O($q$). By construction this field is symmetric and has a gauge covariant derivative associated with it:
\begin{equation}
    D_i h^{\alpha\beta} = \partial_i h^{\alpha\beta} + 2 A_i^\gamma f_{\gamma\delta}{}^{(\alpha|} h^{\delta|\beta)}\,.
\end{equation}
Finally, the standard $H$-flux is twisted by the Chern-Simons three-form of the gauge connection to give rise to
\begin{equation}
    \widehat{H}_{ijk} = H_{ijk} + 3 \partial_{[i} A_j^\alpha A_{k]}^\beta \kappa_{\alpha\beta} + A_i^\alpha A_j^\beta A_k^\gamma f_{\alpha\beta\gamma}\,.\label{eq:Hijk}
\end{equation}
As we will see in the following, the bilinear $\widetilde{\kappa}_{\alpha\beta}$ appearing in \eqref{eq:hdef} is a positive-definite version of the $\kappa_{\alpha\beta}$ introduced here.

At this point, one can make two fundamental observations:
\begin{enumerate}
    \item As this action should eventually reproduce the bosonic or heterotic low-energy effective actions and their $\alpha'$-corrections, the additional fields $A_i{}^\alpha$ and $h^{\alpha\beta}$ cannot be physical. Therefore, they have to be removed and eventually be written in terms of the physical fields and their derivatives.
    \item To make any sense of this action, we also need to know the Lie algebra which gives rise to the structure coefficients $f_{\alpha\beta}{}^\gamma$ and the invariant pairing $\kappa_{\alpha\beta}$.
\end{enumerate}
The rest of this section will be devoted to addressing these two observations, and thereby show all the salient features of our approach.

\subsection{Identification}\label{sec:identification}
We start here by taking care of the auxiliary fields appearing in the action \eqref{eqn:action}. For convenience, from here on we will exploit the relation \eqref{eq:hdef} and consider $\Pi^{\alpha\beta}$ as a fundamental field instead of $h^{\alpha\beta}$.

Inspired by the groundbreaking work of Bergshoeff and de Roo \cite{Bergshoeff:1988nn,Bergshoeff:1989de} and its generalization in the framework of DFT \cite{Baron:2018lve,Baron:2020xel,Baron:2026uou}, we remove $A_i^\alpha$'s and $\Pi^{\alpha\beta}$'s by identifying them with their corresponding field strengths.
We originally derived the explicit form of this identification from torsion constraints arising in a modified Pol\'a\v{c}ek and Siegel construction \cite{Polacek:2013nla}. While all the background material is discussed in full detail in \cite{Gitsis:2026ufz}, here we just write down the relevant field strengths
\begin{equation}\label{eq:Omegat}
    \begin{aligned}
        \Omegat^{\mu\nu\rho}   &= f_{\alpha\beta\gamma} \Pi^{\mu\alpha} \Pi^{\nu\beta} \Pi^{\rho\gamma}\,, \\
        \Omegat_i{}^{\nu\rho}  &= \left(\partial_i \Pi^{\nu\alpha} + A_i{}^\beta \Pi^{\nu\gamma} f_{\beta\gamma}{}^\alpha \right) \Pi^\rho{}_\alpha\,, \\
        \Omegat_{ij}{}^{\rho}  &= \left( 2 \partial_{[i} A_{j]}{}^\alpha + A_i{}^\beta A_j{}^\gamma f_{\beta\gamma}{}^\alpha \right) \Pi^\rho{}_\alpha = F_{ij}{}^\alpha \Pi^\rho{}_\alpha \,, \\
        \Omegat_{ijk}          &= 3 \partial_{[i} A_j{}^\alpha A_{k]}{}^\beta \kappa_{\alpha\beta} + A_i{}^\alpha A_j{}^\beta A_k{}^\gamma f_{\alpha\beta\gamma}\,,
    \end{aligned}
\end{equation}
that arise as generalizations of the Chern-Simons three-form.

In order to write explicitly the identification of the $A_i{}^\alpha$'s and $\Pi^{\alpha\beta}$'s in terms of these generalized Chern-Simons, we have to take into account the coset structure O($p,q$)/O($p$)$\times$O($q$) in which $h^{\alpha\beta}$ is valued. This amounts to defining a chiral splitting of the Greek indices as\footnote{Notice that the chiral underbarred Greek indices here have nothing to do with the notation for the covariant derivatives introduced in \eqref{eq:underline}.}
\begin{equation}\label{eq:underoverlined}
    A_i^\alpha = \begin{pmatrix} A_i^{\alphaL} & A_i^{\alphaR} \end{pmatrix}\,, \qquad \text{or} \qquad
    \Pi^{\alpha\beta} = \begin{pmatrix}
        \Pi^{\alphaL\betaL} & \Pi^{\alphaL\betaR} \\
        \Pi^{\alphaR\betaL} & \Pi^{\alphaR\betaR}
    \end{pmatrix}\,.
\end{equation}
Here underbarred indices run from $1,\dots,p$, while their overbarred counterparts from $1,\dots,q$. This notation is natural from the top-down perspective we took in \cite{Gitsis:2026ufz}. But it makes explicit computations rather cumbersome, especially if using computer algebra systems. For this reason we will turn to a more convenient notation. Consider a generic field $\Psi$ with $r$ Latin and $s$ Greek indices. Expanding it in derivatives, its $n$\textsuperscript{th} order components will be denoted as
\begin{equation*}
    \Psi^{(n)}_{\pm_1 \pm_2 \dots \pm_s}{}_{i_1 i_2\dots i_r}{}^{\nu_1 \nu_2 \dots \nu_s}\,.
\end{equation*}
Here every Greek index carries a sign, with $-$ corresponding to overbarred indices in \eqref{eq:underoverlined}, and $+$ corresponding to underbarred ones. Moreover, while in \cite{Gitsis:2026ufz} we wrote equations both in flat and curved indices, here we will always consider curved ones.

At this point, we have to highlight an interesting feature of the procedure. A field strength is the derivative of a potential. Therefore, it carries an extra index. Naively, this would make it impossible to identify the two objects. The resolution of this problem comes from a technique developed in \cite{Gitsis:2024gfb} and dubbed \emph{splitting of indices}: Each Greek index, like $\mu$, can be decomposed into three different pairs, $\la i_1 i_2 \ra$, $\la i_1 \mu_2 \ra$, and $\la \mu_1 \mu_2\ra$. If two indices of the same kind appear, we have antisymmetry under their exchange. This procedure might seem odd at first sight. However, as discussed also in \cite{Gitsis:2026ufz}, it is grounded in the construction of the Lie algebra that governs the action \eqref{eqn:action}. As one might expect, the procedure does not stop after the first splitting: Greek indices which arise from a splitting can be split again, and again, and again. In this way we clearly see that the Lie algebra we are considering is infinite dimensional.
Referring to the convention we introduced before to distinguish between chiral sectors, the splitting procedure preserves the chirality. For this reason, each time we have a split index, like $\la i_1 i_2 \ra$, $\la i_1 \mu_2 \ra$ or $\la \mu_1 \mu_2\ra$, we can assign a single sign to it.

\subsubsection{Fundamental fields}
After these conventions are settled, the identification for $n>1$ can be finally written as
\begin{equation}\label{eq:identificationcomponents}
    \begin{aligned}
        A^{(n)}_{\pm}{}_{i \la j k\ra} &=& \tfrac12 &  \Omegat^{(n)}{}_{ijk} \,, \qquad\qquad & \Pi^{(n)}_{\pm\mp}{}^{\rho}{}_{\la jk \ra} &=& \tfrac{1}{2} & \Omegat_{\pm}^{(n)}{}_{jk}{}^{\rho} \,,\\
        A^{(n)}_{\pm}{}_{i\la j}{}^{\sigma \ra} &=& \mp \tfrac1{\sqrt{2}}& \Omegat^{(n)}_{\pm}{}_{ij}{}^\sigma \,, \qquad & 
        \Pi^{(n)}_{\pm\mp}{}^{\rho}{}_{\la j}{}^{\sigma \ra} &=& \pm \tfrac{1}{\sqrt{2}}& \Omegat^{(n)}_{\mp\pm}{}_{j}{}^{\sigma\rho} \,,\\
        A^{(n)}_{\pm}{}_i{}^{\la \sigma \tau \ra} &=&& \Omegat^{(n)}_{\pm\pm}{}_i{}^{\sigma \tau} \,, \qquad &
        \Pi^{(n)}_{\pm\mp}{}^{\rho \la \sigma \tau \ra} &=&& \Omegat^{(n)}_{\pm\mp\mp}{}^{\rho\sigma\tau}\,.
    \end{aligned}
\end{equation}

One might notice that \eqref{eq:identificationcomponents} only fixes the mixed parts of the $\Pi^{\mu\nu}$ fields, $\Pi^{(n)}_{\pm\mp}{}^{\mu\nu}$. But of course the chiral components $\Pi^{(n)}_{\pm\pm}{}^{\mu\nu}$ need to be fixed too. However, since $\Pi$ is an O($p$,$q$) element, all its chiral components $\Pi_{\mathrm{C}}$ can be derived from their mixed counterparts $\Pi_{\mathrm{M}}$ from the relation \cite{Gitsis:2026ufz}
\begin{equation}\label{eq:PiCinTermsOfPiM}
    \Pi_{\mathrm{C}} = \sqrt{1 + \Pi_{\mathrm{M}}^2} = 1 + \sum_{k=1}^\infty \binom{\nicefrac12}{k} \Pi_{\mathrm{M}}^{2k}\,,
\end{equation}
which makes use of the half-binomial coefficients
\begin{equation}\label{eq:Taylor1}
    \binom{\nicefrac12}{k} = \frac{(-1)^{k-1}(2k-3)!!}{2^k k!}\,, \quad \text{for } k \ge 1\,, \quad \text{with } (-1)!! = 1\,,
\end{equation}
in the Taylor series expansion. Here we treated $\Pi = \Pi_{\mathrm{M}} + \Pi_{\mathrm{C}}$ as a matrix with its second index lowered by the bilinear $\kappa_{\alpha\beta}$. To explicitly compute all the chiral contributions at a given order $n$, we start from
\begin{equation}\label{eq:PiM2}
    (\Pi^2_\mathrm{M})^{(n)}_{\pm\pm}{}^{\mu\nu} = \sum_{p=2}^{n-2} \Pi{}^{(p)}_{\pm\mp}{}^{\mu\rho} \kappa_{\mp}{}_{\rho\sigma} \Pi^{(n-p)}_{\mp\pm}{}^{\sigma\nu}\,,
\end{equation}
with the boundaries of the sum taking into account that all the $\Pi$'s from the identification \eqref{eq:identificationcomponents} have at least two derivatives. Notice that we assigned a single sign to the bilinear $\kappa_{\alpha\beta}$. As we will discuss in subsection~\ref{sec:LieAlgebra}, $\kappa_{\alpha\beta}$ and $f_{\alpha\beta}{}^{\gamma}$ are indeed fully-chiral: their indices need to be either all underbarred or all overbarred. Thus, for the sake of brevity, we write a single sign for each.
\eqref{eq:PiM2} is the seed for the recursion
\begin{equation}\label{eq:PiMEvenPower}
     (\Pi^{2k}_\mathrm{M})^{(n)}_{\pm\pm}{}^{\mu\nu} =
    \sum_{p=2(2k-2)}^{n-4} (\Pi_{\mathrm{M}}^{2k-2}){}^{(p)}_{\pm\pm}{}^{\mu\rho} \kappa_\pm{}_{\rho\sigma} (\Pi_{\mathrm{M}}^2)^{(n-p)}_{\pm\pm}{}^{\sigma\nu}\,, \quad k>1\,,
\end{equation}
generating the higher chiral $\Pi$'s. By taking into account that $\Pi_{\mathrm{M}}^{2k}$ contains at least $4k$ derivatives, the Taylor series of \eqref{eq:PiCinTermsOfPiM} truncates to
\begin{equation}\label{eq:pichiral}
    \Pi^{(n)}_{\pm\pm}{}^{\mu\nu} = \sum_{k=1}^{\lfloor n/4 \rfloor}
    \binom{\nicefrac12}{k} (\Pi_\mathrm{M}^{2k})^{(n)}_{\pm\pm}{}^{\mu\nu}\,, \qquad \text{for all } n>0\,.
\end{equation}

Now that we fixed the fully-chiral components of $\Pi$, there is still one last subtlety with the identification of $\Pi_{\pm\mp}^{(n)}{}^{\mu\nu}$ we have to address. It arises again from the fact that $\Pi$ is an element of O($p$,$q$) and thus its mixed components have to satisfy
\begin{equation}\label{eq:PiAsym}
    \Pi_{+-}^{(n)}{}^{\mu\nu} = - \Pi_{-+}^{(n)}{}^{\nu\mu}\,.
\end{equation}
On the other hand, the identification \eqref{eq:identificationcomponents} fixes $\Pi_{+-}$ and $\Pi_{-+}$ independently, apparently violating the equation. The resolution to this puzzle is that
\begin{equation}
    \Pi_{+-}^{(n)}{}^{\mu\nu} + \Pi_{-+}^{(n)}{}^{\nu\mu} \simeq 0\,,
\end{equation}
holds up to Bianchi identities.
To avoid the necessity of imposing these Bianchi identities after the action is computed, we identify just one of the two mixed projections, $\Pi_{+-}$ or $\Pi_{-+}$, and directly fix the other one according to \eqref{eq:PiAsym}. We choose $\Pi_{+-}$, because it results in the smallest number of terms for the contributions to the action which we present in section~\ref{sec:comparison}. As a consequence, the swap of the left- and right-movers is a symmetry of the action up to Bianchi identities, integration by parts, and field redefinitions.

Now that we exhausted the analysis of the properties of the $\Pi^{\alpha\beta}$'s, we turn to the $h^{\alpha\beta}$'s.
Although they are not fundamental fields since they can be obtained through \eqref{eq:hdef}, they explicitly appear in the action \eqref{eqn:action}, and thus it is convenient to look at some of their properties.
Taking into account that
$\Pi = \Pi_{\mathrm{M}} + \Pi_{\mathrm{C}}$ is an O($p$,$q$) element and that $\Pi_{\mathrm{M}}$ and $\Pi_{\mathrm{C}}$ commute, \eqref{eq:hdef} simplifies to \cite{Gitsis:2026ufz}
\begin{equation}
    h = \widetilde{\kappa}\, \Pi^2\,,
    \quad \text{with} \quad
    \Pi^2 = 1 + 2 \Pi_{\mathrm{M}}^2 + 2 \Pi_{\mathrm{M}} \Pi_{\mathrm{C}}\,.
\end{equation}
Hence, $h^{(0)} = \widetilde{\kappa}^{-1}$, the formal inverse of $\widetilde{\kappa}$, and the higher orders are given by
\begin{align}
        h^{(n)}_{\pm\pm}{}^{\mu\nu} &= \mp 2\, (\Pi^2_\mathrm{M})^{(n)}_{\pm\pm}{}^{\mu\nu}\,, \nn \\
        h^{(n)}_{\pm\mp}{}^{\mu\nu} &= \mp 2 \Big( \Pi^{(n)}_{\pm\mp}{}^{\mu\nu} + \sum_{p=2}^{n-4} \Pi^{(p)}_{\pm\mp}{}^{\mu\rho} \kappa_{\mp}{}_{\rho\sigma} \Pi^{(n-p)}_{\mp\mp}{}^{\sigma\nu} \Big)\,, \qquad \text{for all } n>0\,. \label{eq:hexpanded}
\end{align}

\subsubsection{Chern-Simons terms}
Together, \eqref{eq:identificationcomponents} and \eqref{eq:pichiral} allow us to eliminate all auxiliary fields after fixing the lowest contributions to the generalized Chern-Simons terms \cite{Gitsis:2026ufz}. Except for the covariant derivatives, they are the only sources of spin connections. First, we have
\begin{equation}\label{eq:F2}
    \Omegat^{(2)}_{\pm}{}_{ij\la kl \ra}  = \pm R^{(\pm)}{}_{ijkl}\,,
\end{equation}
where we introduced the $H$-twisted Riemann tensors
\begin{equation}
    R^{(\pm)}{}_{ijkl}= R_{ijkl} \pm \nabla_{[i}H_{j]kl} +\tfrac{1}{2}H_{[i|k}{}^{ n}H_{|j] n l}\,.
\end{equation}
Both transform covariantly under diffeomorphisms, $B$-field gauge transformations and Lorentz transformations. Furthermore, we need
\begin{equation}\label{eq:Omegat3}
    \Omegat^{(3)}_{i j k} = -\frac{3 a}2 \Omega^{(-)}_{i j k} + \frac{3 b}2 \Omega^{(+)}_{i j k}\,,
\end{equation}
where we defined the $H$-twisted Chern-Simons three-forms
\begin{equation}\label{eq:OmegapmintermsofOmega}
    \Omega_{i j k}^{(\pm)} = \Omega_{i j k} \pm \tfrac{1}{2}\partial_{[i}(H_{j}{}^{l m} \omega_{k]m l}) \pm\tfrac{1}{2}H_{[i}{}^{l m}R_{j k] m l} +\tfrac{1}{4}\nabla_{[i}H_{j}{}^{l m}H_{k] m l} \pm\tfrac{1}{12}H_{i l}{}^m H_{j m }{}^n H_{k n}{}^l\, ,
\end{equation}
with the convention that the Chern-Simons for the ordinary spin connection $\omega_{ijk}$ is given by
\begin{equation}
    \Omega_{i j k} = \omega_{[i}{}^{lm}\partial_j \omega_{k]ml}+\tfrac{2}{3}\omega_{[i| n}{}^m \omega_{|j| m}{}^l \omega_{|k]l}{}^{n}\,.
\end{equation}
The two terms \eqref{eq:F2} and \eqref{eq:Omegat3} will source all the other expressions which arise from the iterative identification procedure, therefore they play a special role as fundamental building blocks of the action.

Note that the two different twisted Riemann tensors which we use are not independent from each other. They are rather related by
\begin{equation}
    R^{(+)}_{ijkl} - R^{(-)}_{klij} = 2 \nabla_{[i} H_{jkl]} = 0\,.
\end{equation}
Moreover, $\Omegat^{(3)}_{ijk}$ can be shifted by an exact three-form, as this would just amount to a field redefinition of the $B$-field \cite{Gitsis:2026ufz}. Consequently, there is a freedom in choosing it. We will come back to this point in section~\ref{sec:comparison}.

Now that we have discussed the initial contributions to the generalized Chern-Simons form that appear in the expansions of \eqref{eq:Omegat}, we are ready to analyze the remaining components in full generality. Their derivation is discussed in detail in \cite{Gitsis:2026ufz}. Repeating the arguments here will not lead to any new insights. Therefore, we just restate the corresponding expansions in our adapted notation as
\begin{align}
    \Omegat^{(n)}_{\pm_1 \pm_2 \pm_3}{}^{\rho\sigma\tau} &=& &\sum_{m=2}^{n-2} \Big( \Pi^{(m)}_{\pm_1 \pm_3}{}^{\rho\mu} \Pi^{(n-m)}_{\pm_2 \pm_3}{}^{\sigma\nu} f_{\pm_3}{}_{\mu\nu}{}^{\tau} + \Pi^{(m)}_{\pm_2 \pm_1}{}^{\sigma\mu} \Pi^{(n-m)}_{\pm_3 \pm_1}{}^{\tau\nu} f_{\pm_1}{}_{\mu\nu}{}^{\rho} \nn\\
    && &\qquad + \Pi^{(m)}_{\pm_3 \pm_2}{}^{\tau\mu} \Pi^{(n-m)}_{\pm_1 \pm_2}{}^{\rho\nu} f_{\pm_2}{}_{\mu\nu}{}^{\sigma} \Big) \nn\\
    && + &\sum_{m=2}^n \sum_{l=2}^{n-m-2} \Pi^{(m)}_{\pm_1\bullet}{}^{\rho\mu} \Pi^{(l)}_{\pm_2\bullet}{}^{\sigma\nu} \Pi^{(n-m-l)}_{\pm_3\bullet}{}^{\tau\lambda} f_{\bullet}{}_{\mu\nu\lambda}\,, \label{eq:finalOmegatmunurho}\\[0.5em]
    \Omegat^{(n)}_{\pm_1 \pm_2}{}_i{}^{\rho\sigma} &=& &\sum_{m=3}^n G^{(m)}_{\pm_1 \bullet}{}_i{}^{\rho\alpha} \kappa_{\bullet}{}_{\alpha \beta} \Pi^{(n-m)}_{\pm_2 \bullet}{}^{\sigma\beta}\,,\\
    \Omegat^{(n)}_{\pm}{}_{ij}{}^\rho &=& &\sum_{m=2}^{n} F^{(m)}_{\bullet}{}_{ij}{}^\beta \kappa_\bullet{}_{\beta\gamma} \Pi^{(n-m)}_{\pm \bullet}{}^{\rho\gamma}\,, \qquad \text{for $n>2$}\,,\label{eq:OmegatijrhoID}\\[0.5em]
    \Omegat^{(n)}_{ijk} &\simeq& 3\, &F^{(2)}_{\bullet}{}_{[ij}{}^\rho A^{(n-2)}_{\bullet}{}_{k]}{}^\sigma \kappa_{\bullet}{}_{\rho\sigma} \nn\\ 
    && + \frac32 & \sum_{m=2}^{n-3} F^{(m+1)}_{\bullet}{}_{[ij}{}^\rho A^{(n-m-1)}_{\bullet}{}_{k]}{}^\sigma \kappa_{\bullet}{}_{\rho\sigma}\nn\\
    && - \frac12 &\sum_{m=2}^{n-4} \sum_{l=2}^{n-m-2} A^{(m)}_{\bullet}{}_i{}^\rho A^{(l)}_{\bullet}{}_j{}^\sigma A^{(n-m-l)}_{\bullet}{}_k{}^\tau f_{\bullet}{}_{\rho\sigma\tau}\,, \qquad \text{for $n>3$}\,. \label{eq:finalOmegatijk}
\end{align}
To keep the expressions as concise as possible, we introduced here the notation $\bullet$ to indicate a sum over the two different chiralities. Thus each $\bullet$ gives rise to two terms, one where each instance of $\bullet$ is replaced by a $+$, and a second one where it is replaced by a $-$. Moreover, we introduced the equivalence symbol $\simeq$ in the last equation to highlight that we are removing from $\Omegat^{(n)}_{ijk}$ an exact contribution that can always be reabsorbed through a $B$-field redefinition \cite{Gitsis:2026ufz}.
Finally, we also have to expand the field 
\begin{align}
    G^{(n)}_{\pm_1\pm_2}{}_i{}^{\rho\sigma} &=& &
    \nabla^{(\pm_1\pm_2)}{}_i \Pi^{(n-1)}_{\pm_1\pm_2}{}^{\rho\sigma} \nn \\
    && + &\sum\limits_{m=2}^{n-2} \Big(A^{(m)}_{\pm_1}{}_i{}^\beta f_{\pm_1}{}_{\beta\gamma}{}^\rho \Pi^{(n-m)}_{\pm_1 \pm_2}{}^{\gamma \sigma}  +  A^{(m)}_{\pm_2}{}_i{}^\beta f_{\pm_2}{}_{\beta\gamma}{}^\sigma \Pi^{(n-m)}_{\pm_1 \pm_2}{}^{\rho \gamma} \Big)\,,\label{eq:Gialphabeta}\\
    \intertext{introduced in \cite{Gitsis:2026ufz}, and the field strength}
    F^{(n)}_{\pm}{}_{ij}{}^\rho &=& 2\, & \nabla^{(\pm)}{}_{[i} A^{(n-1)}_{\pm}{}_{j]}{}^\rho \mp H_{ij}{}^k  A^{(n-1)}_{\pm}{}_{k}{}^{\rho} \nn\\
    &&+&\sum\limits_{l=2}^{n-2} A^{(l)}_{\pm}{}_i{}^{\sigma} A^{(n-l)}_{\pm}{}_j{}^\tau f_{\pm}{}_{\sigma\tau}{}^\rho\,, \quad n>2\,.\label{eq:FijalphaExpanded}
\end{align}
Two new kinds of derivatives appear here. The first one is the covariant derivative
\begin{equation}
    \nabla^{(\pm)}{}_i A_{\pm}{}_j{}^\rho = \nabla_i A_{\pm}{}_j{}^\rho \pm \tfrac{1}{2} H_{ij}{}^k A_{\pm}{}_k{}^\rho + \tfrac{1}{2} H_{\pm}{}_{i\sigma}{}^\rho A_{\pm}{}_j{}^\sigma\,,
\end{equation}
with
\begin{equation}
    H_{\pm}{}_{i\mu}{}^{\nu}= H_i{}^{mn} f_{\pm}{}_{\la mn\ra\mu}{}^\nu\,,
\end{equation}
associated to the curvatures $R^{(\pm)}$. Here, $H_\pm$ already contains the sign of the torsion, as will become clear in section \ref{sec:LieAlgebra}, where we will see that $f_\pm$ depends on $\eta_\pm$ through \eqref{eq:expandedconstr} and \eqref{eq:modifiedeta}. The second one,
\begin{equation}
    \nabla^{(\pm_1\pm_2)}{}_i \Pi_{\pm_1\pm_2}{}^{\rho\sigma} = \nabla_i \Pi_{\pm_1\pm_2}{}^{\rho\sigma} + \tfrac{1}{2} H_{\pm_1}{}_{i\gamma}{}^\rho \Pi_{\pm_1\pm_2}{}^{\gamma\sigma} + \tfrac{1}{2} H_{\pm_2}{}_{i\gamma}{}^\sigma \Pi_{\pm_1\pm_2}{}^{\rho\gamma}\,,
\end{equation}
acts with $\nabla^{(\pm_1)}$ on the first index of $\Pi$ and with $\nabla^{(\pm_2)}$ on the second one.

Although some of the equations in this subsection might look complicated at first sight, it is important to remark that the basic idea behind the identification is very simple. Equations \eqref{eq:Omegat}, \eqref{eq:identificationcomponents} and \eqref{eq:PiCinTermsOfPiM} are all the ingredients we need. Everything else just arises by expanding these relations in terms of the number of derivatives they carry.

\subsection{Index trees}\label{sec:indextrees}
Evaluating the equations introduced in the last subsection requires summing over Greek indices. But we learned these indices have in general an infinite range, since they can be split in principle into an infinite number of Latin ones. This immediately raises the question: How can they be summed over in a meaningful way?

In \cite{Gitsis:2026ufz} we made use of a recursive procedure, which eventually terminates and thereby circumvents the problem. However, its implementation in a computer algebra system comes with some caveats. Therefore, we present here a more direct approach. It starts with enumerating all possible ways in which the Greek indices can be split. After the splitting is done completely, one is left only with Latin indices. We call the number of these indices the \emph{rank} of a splitting. As an example, consider a vector $V^\alpha$ whose index has rank 4. We have five different options to split $\alpha$, that can be represented as trees whose leaves are labeled by Latin indices:
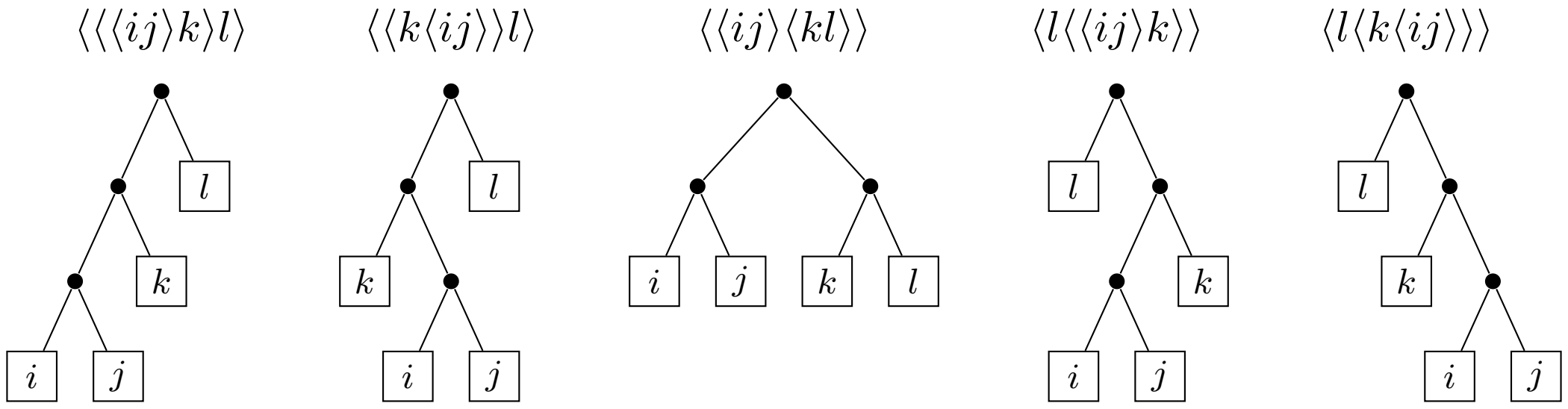
\begin{equation}\label{eq:trees}
    \tikz[btree]{
        \matrix[
            column sep=2em,
            ampersand replacement=\&,
        ] {
            \pic {tree1}; \&
            \pic {tree2}; \&
            \pic {tree3}; \&
            \pic {tree4}; \&
            \pic {tree5}; \\
        };
    }
\end{equation}
However, employing the antisymmetry between the arguments of each splitting, we can relate some of them:
\begin{equation}
    V_{\la\la\la i j \ra k \ra l \ra} = - V_{\la\la k \la i j \ra\ra l \ra} = - V_{\la l \la \la i j \ra k \ra \ra} = V_{\la l \la k \la i j \ra \ra \ra}\,.
\end{equation}
Therefore, in any rank 4 index contraction, only the first and the third tree in \eqref{eq:trees} have to be considered. Of course the first tree has to be weighted by 4 to take into account the number of splittings correctly. To introduce a procedure that automatically singles out only the independent trees, we define \emph{left-heavy trees} as binary trees where at every internal node the left branch has more leaves than the right one or, if both have the same number of leaves, at least the same depth.\footnote{Starting from rank 10, there are different shapes with the same number of leaves and the same depth. Then any fixed ordering of the shapes can be used instead.} This leaves us with the following prescription for the summation over indices with a fixed rank $r$:
\begin{enumerate}
    \item construct the set of all left-heavy trees $T_r$ with $r$ leaves,
    \item sum over all of them,
    \item weight each summand by the multiplicity $\mathrm{mult}(t)$ of its tree $t\in T_r$\,.
\end{enumerate}
We have now to specify the multiplicity. Let the \emph{subtrees} of a tree $t$ be the trees obtained by removing the top node of $t$. In general, with this procedure one generates two of such trees, a left one $l(t)$ and a right one $r(t)$. The multiplicity of $t$ can then be defined recursively as
\begin{equation}
    \mathrm{mult}(t) = \begin{cases}
        \phantom{2}\, \mathrm{mult}(l(t))^2 & l(t) = r(t) \\
        2\,\mathrm{mult}(l(t))\,\mathrm{mult}(r(t)) \quad & l(t) \ne r(t) \\
        1 & \text{if $t$ is a leaf}\,.
    \end{cases}
\end{equation}
Note that when comparing two trees only their shape has to be taken into account and not the explicit labels of their leaves.

Still, the problem persists that a Greek index in general contains splittings of all possible ranks, starting from rank two. The fact that spares us from an infinite sum is that each quantity that we expanded in derivatives in the last subsection has an upper bound on the rank of its Greek indices. For any splitting beyond this bound it vanishes and thus all the sums over dummy indices become finite. Another useful observation is that contributing ranks for a field can be either all even or all odd because allowed ranks always increase in steps of two. Starting from these two ideas, we introduce for any field
\begin{equation*}
    \Psi^{(n)}_{\pm_1 \pm_2 \dots \pm_s}{}_{i_1 i_2\dots i_r}{}^{\nu_1 \nu_2 \dots \nu_s}
\end{equation*}
the following constraints on its index ranks:
\begin{equation}
    \sum_{i=1}^s \rank(\nu_i) \begin{cases} 
        \le n + 2 - r \\
        = n - r \mod 2
    \end{cases},
    \quad \text{with } \rank(\nu_i)\ge2\,.
\end{equation}
For composite fields, combinations of these bounds have to be taken into account. They will always make them more restrictive. Consider for example $(\Pi^{2k}_\mathrm{M})^{(n)}_{\pm\pm}{}^{\mu\nu}$. Combining the bounds in \eqref{eq:PiMEvenPower}, we find
\begin{equation}
    \rank(\mu) + \rank(\nu) \le n + 4 ( 1 - k ) < n + 2\,, \quad \text{for} \quad k > 0\,,
\end{equation}
without imposing any further constraints on $\kappa_{\pm}{}_{\mu\nu}$.

\subsection{Recursive construction of the Lie algebra}\label{sec:LieAlgebra}
The last ingredient we need to perform the full identification and compute the action, is the Lie algebra described by the structure coefficients $f_{\alpha\beta}{}^\gamma$. As explained in \cite{Gitsis:2026ufz}, it can be constructed recursively from the symmetric $ad$-invariant pairing $\kappa_{\alpha\beta}$ which has to satisfy
\begin{equation}\label{eq:kappaAdinv}
    2 f_{\alpha(\beta}{}^\delta \kappa_{\gamma)\delta} = 0\,.
\end{equation}
All the information about $\alpha'$-corrections is exclusively contained in this pairing. For the full derivation of the structure coefficients' recursive formula, we refer to \cite{Gitsis:2026ufz}. Here we only state the result
\begin{equation}\label{eq:expandedconstr}
    f_{\pm}{}^{\la \Ic_1 \Ic_2 \ra \la \Jc_1 \Jc_2 \ra}{}_{\la \Kc_1 \Kc_2 \ra}=  2 \delta_{[\Kc_1}^{[\Ic_1} \eta_{\pm}{}^{\Ic_2][\Jc_2} \delta_{\Kc_2]}^{\Jc_1]}-2\delta_{[\Kc_1}^{[\Ic_1}f_{\pm}{}^{\la \Jc_1 \Jc_2 \ra | \Ic_2]}{}_{\Kc_2]} +2 \delta_{[\Kc_1}^{[\Jc_1}f_{\pm}{}^{\la \Ic_1 \Ic_2 \ra | \Jc_2]}{}_{\Kc_2]}\,,
\end{equation}
which is already adapted to our treatment of chiral Greek indices. We introduced here calligraphic capital indices to present the recursive formula in a compact form. To see how they are defined, take for example a one-form $\varphi_{\Ic}$ and a vector $V^{\Ic}$:
\begin{equation}
    \varphi_{\Ic} = \begin{pmatrix} \varphi_i & \varphi^\mu \end{pmatrix}\,,
    \qquad
    V^{\Ic} = \begin{pmatrix} V^i & V_\mu \end{pmatrix}\,.
\end{equation}
This clearly shows that the calligraphic indices combine target space and gauge indices. To compute the right-hand side of \eqref{eq:expandedconstr} we need the metric\footnote{Note that there is a mistake in \cite{Gitsis:2026ufz}, where the opposite signs are used on the right-hand side. It is subtle to spot this issue at order $\alpha'^2$, because the affected terms drop out from the action due to field redefinitions. We are very grateful to Yuho Sakatani for pointing out this mistake to us. There are different ways to fix it. Here we have chosen a minimal modification in comparison with \cite{Gitsis:2026ufz}.}
\begin{equation}\label{eq:modifiedeta}
    \eta_{\pm}{}^{\Ic\Jc} = \begin{pmatrix}
        \mp g^{ij} & 0 \\
        0 & \kappa_{\pm}{}_{\mu\nu}
    \end{pmatrix}.
\end{equation}
It contains the inverse space-time metric $g^{ij}$ and the bilinear $\kappa_{\pm}{}_{\mu\nu}$. Since the algebra decomposes into a fully chiral and a fully anti-chiral contribution, it is sufficient to indicate the chirality with $\pm$ just once and not separately for every Greek index. Moreover, the definition of the Kronecker $\delta$
\begin{equation}
    \delta_{\Jc}^{\Ic} = \begin{pmatrix}
        \delta^i_j & 0 \\
        0 & \delta_\mu^\nu
    \end{pmatrix},
\end{equation}
has to take into account the index splitting procedure discussed in the last subsections. Therefore, we obtain for it the recursive relation
\begin{equation}
    \delta_{\la\Ic_1 \Ic_2\ra}^{\la\Jc_1 \Jc_2\ra} = \delta_{[\Ic_1}^{\Jc_1} \delta_{\Ic_2]}^{\Jc_2}\,.
\end{equation}

It is now clear that splitting the indices successively in $f_{\pm}{}_{\mu\nu}{}^\rho$ leads to long expressions. To present them in a more compact form, which takes into account all the symmetries of the resulting Latin indices, we introduce the Lie algebra valued one-forms $\theta_{\pm}{}^\mu$. They are dual to the algebra generators $t_{\pm}{}_\nu$, and thus satisfy
\begin{equation}
    \theta_{\pm}{}^\mu( t_{\pm}{}_\nu ) = \delta^\mu_\nu\,, \qquad \text{and} \qquad
    \theta_{\pm}{}^\mu( t_{\mp}{}_\nu ) = 0\,.
\end{equation}
With these one-forms, we can define
\begin{equation}
    f_\pm := \tfrac12 f_{\pm}{}_{\mu\nu}{}^\rho \theta_{\pm}{}^\mu \wedge \theta_{\pm}{}^\nu t_{\pm}{}_\rho\,,
\end{equation}
and eventually obtain
\begin{equation}
    \begin{aligned}
        f_\pm =  \mp\, &\theta_{\pm}{}_{\la ik\ra} \wedge \theta_{\pm}{}_{\la j}{}^{k\ra}\, t_{\pm}{}^{\la ij\ra}
        \mp 2\, \theta_{\pm}{}_{\la\la ij\ra l\ra} \wedge \theta_{\pm}{}_{\la k}{}^{l\ra}\, t_{\pm}{}^{\la\la ij\ra k\ra}
        \mp 4\, \theta_{\pm}{}_{\la\la il\ra k\ra} \wedge \theta_{\pm}{}_{\la j}{}^{l\ra}\, t_{\pm}{}^{\la\la ij\ra k\ra} \\
        + &\kappa_{\pm}{}^{\la ij\ra\la kl\ra}\, \theta_{\pm}{}_{\la\la ij\ra m\ra} \wedge \theta_{\pm}{}_{\la\la kl\ra n\ra}\, t_{\pm}{}^{\la mn\ra}
        + \dots\,.
    \end{aligned}
\end{equation}
Obviously, this expression will never terminate. Therefore, we only show here contributions with $\rank(\mu)+\rank(\nu)+\rank(\rho)\le 8$. In this explicit formulation it becomes obvious that $f_{\alpha\beta}{}^\gamma$ is fully determined by \eqref{eq:expandedconstr} in terms of $\kappa_{\alpha\beta}$.

We come now to the choice of $\kappa_{\alpha\beta}$.
In principle any symmetric $\kappa_{\alpha\beta}$ which satisfies \eqref{eq:kappaAdinv} will give rise to a consistent theory. A canonical choice is the appropriately scaled Killing metric \cite{Gitsis:2026ufz}. This follows the algebra splitting into a chiral and anti-chiral contribution. The resulting bilinears can be both scaled independently. After an appropriate regularization, again a recursive relation arises which allows for a direct computation of all its components. Adapted to our conventions, it is given by \cite{Gitsis:2026ufz}
\begin{equation}\label{eq:splitkappa}
    \kappa_{\mp}{}^{\la\Ic_1 \Ic_2\ra\la\Jc_1\Jc_2\ra} = \pm \genfrac{}{}{0pt}{}{a}{b} \tfrac12 \Big( \eta_{\mp}{}^{\Ic_1[\Jc_1}\eta_{\mp}{}^{\Ic_2|\Jc_2]} +  f\kappa_{\mp}{}^{\la\Ic_1\Ic_2\ra [\Jc_1 \Jc_2]} + f\kappa_{\mp}{}^{\la\Jc_1\Jc_2\ra [\Ic_1 \Ic_2]}\Big)\,.
\end{equation}
The notation here indicates that for the $-$ sector the coefficient is set to be $a$, while for the $+$ sector it is $b$. In this way we introduce in the theory the two deformation parameters that will control the $\alpha'$-corrections of the action in a gBdR fashion. It should be noted that we used here the index-lowered version of the structure coefficients
\begin{equation}
    f\kappa_\pm{}_{\mu\nu\rho} := f_{\pm}{}_{\mu\nu}{}^\sigma \kappa_{\pm}{}_{\sigma\rho}
\end{equation}
instead of $f_{\alpha\beta}{}^\gamma$.

To present the leading contributions coming from \eqref{eq:splitkappa} in a compact form, we again use the one-forms $\theta_{\pm}{}^\mu$ to define
\begin{equation}
    \kappa_{\mp}{} := \kappa_{\mp}{}_{\mu\nu} \theta_{\mp}{}^\mu \theta_{\mp}{}^\nu\,.
\end{equation}
It is sufficient to compute this quantity for one sector, for example
\begin{equation}\label{eq:kappaN8}
    \begin{aligned}
        \kappa_- = &&  \frac{a}{2}\, & \theta_-{}_{\la ij\ra}\, \theta_-{}^{\la ij\ra} \\
        && + a^2 & \Big( \tfrac12\, \theta_-{}_{\la\la ij\ra k\ra}\, \theta_-{}^{\la\la ij\ra k\ra}
        + \theta_-{}_{\la\la ij\ra}{}^{\la i}{}_{k\ra\ra}\, \theta_-{}^{\la jk\ra} \Big) \\
        &&  + a^3 & \Big( \,\,\,\, \theta_-{}_{\la\la ij\ra}{}^{\la i}{}_{k\ra\ra}\, \theta_-{}^{\la\la jl\ra\la k}{}_{l\ra\ra}
        + \tfrac18\, \theta_-{}_{\la\la ij\ra\la kl\ra\ra}\, \theta_-{}^{\la\la ij\ra\la kl\ra\ra}
        + \tfrac12\, \theta_-{}_{\la\la\la ij\ra k\ra l\ra}\, \theta_-{}^{\la\la\la ij\ra k\ra l\ra} \\
        && & - \theta_-{}_{\la\la\la ij\ra k\ra}{}^{\la k}{}_{l\ra\ra}\, \theta_-{}^{\la\la ij\ra l\ra}
        + 2\, \theta_-{}_{\la\la\la ij\ra k\ra}{}^{\la i}{}_{l\ra\ra}\, \theta_-{}^{\la\la jl\ra k\ra}
        + \theta_-{}_{\la\la\la ij\ra}{}^{\la i}{}_{k\ra\ra l\ra}\, \theta_-{}^{\la\la jk\ra l\ra} \\
        & && + \tfrac12\, \theta_-{}_{\la\la\la ij\ra k\ra}{}^{\la \la ij\ra}{}_{l\ra\ra}\, \theta_-{}^{\la kl\ra}
        + \theta_-{}_{\la\la\la ij\ra k\ra}{}^{\la \la i}{}_{l\ra}{}^{k\ra\ra}\, \theta_-{}^{\la jl\ra}
        + 2\, \theta_-{}_{\la\la\la ij\ra}{}^{\la i}{}_{k\ra\ra}{}^{\la j}{}_{l\ra\ra}\, \theta_-{}^{\la kl\ra} \Big)\\
        && + & \dots \,,
    \end{aligned}
\end{equation}
where all terms with $\rank(\mu) + \rank(\nu) > 8$ are suppressed. The opposite sector then arises by flipping the overall sign and swapping $a \leftrightarrow b$. At this point, it is important to note that \eqref{eq:kappaN8} contains the full building plan for the 8-derivative action we will construct in the next subsection.

This nearly completes the discussion of the Lie algebra and its invariant pair. The only detail left before we can continue with the computation of the action is the modified $\widetilde{\kappa}_{\mu\nu}$ appearing in the definition \eqref{eq:hdef} of the scalar field $h^{\alpha\beta}$. As we mentioned before, this object arises after a sign flip:
\begin{equation}\label{eq:kappatilde} 
    \widetilde{\kappa}_{\mp}{}_{\mu\nu} = \pm \kappa_{\mp}{}_{\mu\nu}\,.
\end{equation}

\subsection{The expanded action}
We are now ready to come back to the action \eqref{eqn:action}. In the previous subsections we have seen how all the fields that appear in it are expanded in derivatives. Furthermore, we have derived the iterative relations that allow us to compute all the components of the bilinear ad-invariant pairing $\kappa_{\mu\nu}$, and of the structure constants $f_{\mu\nu}{}^\rho$. Now it is time to gather all these results and to compute the action order by order.

At the leading order, expanding the action one immediately finds the universal two-derivative Lagrangian
\begin{equation}\label{eq:2derivLagr}
    \Lc^{(2)} = R + 4 \nabla_i \phi \nabla^i \phi - \tfrac1{12} H_{ijk} H^{ijk}\,.
\end{equation}
For the subleading orders ($n>2$), it is very convenient to make use of the generalized Chern-Simons forms defined in \eqref{eq:Omegat} for the kinetic terms and of \eqref{eq:hexpanded} for the potential to expand the action as
\begin{align}\label{eq:expandedL}
    \Lc^{(n)}= - \tfrac1{12} &\sum\limits_{m=1}^{n-1} \widehat{H}_{ijk}^{(m)} \widehat{H}^{(n-m)ijk} \nn \\
    + \bullet \tfrac{1}{4} &\sum\limits_{m=2}^{n-2} \Omegat^{(m)}_{\bullet}{}_{ij}{}^{\rho} \Omegat^{(n-m)}_{\bullet}{}^{ij\sigma} \kappa_\bullet{}_{\rho\sigma}\nn\\
    + &\sum\limits_{m=3}^{n-3} \Omegat^{(m)}_{+-}{}_{i}{}^{\rho\sigma}\Omegat^{(n-m)}_{+-}{}^{i\tau\lambda}\kappa_{+}{}_{\rho\tau}\kappa_{-}{}_{\sigma\lambda} + V^{(n)}{}(h)\,,
\end{align}
with
\begin{equation}
    \widehat{H}_{ijk}^{(n)} = \begin{cases}
        H_{ijk} & \text{for } n = 1 \\
        \Omegat^{(n)}_{ijk} & \text{otherwise}\,,
    \end{cases}
\end{equation}
and
\begin{align}
    V^{(n)}{}(h) = \bullet \tfrac14 & \sum\limits_{m=4}^{n-4} f_\bullet{}_{\mu\nu}{}^{\rho} f_\bullet{}_{\sigma\tau\rho}\, h^{(m)}_{\bullet\bullet}{}^{\mu\sigma} h^{(n-m)}_{\bullet\bullet}{}^{\nu\tau} \nn\\
    - \tfrac16 &\sum\limits_{m=2}^{n-4} \sum\limits_{l=2}^{n-m-2} f_{-}{}_{\mu\nu\rho} f_{+}{}_{\sigma\tau\lambda}\, h^{(m)}_{-+}{}^{\mu\sigma} h^{(l)}_{-+}{}^{\nu\tau} h^{(n-m-l)}_{-+}{}^{\rho\lambda} \nn\\
    - \tfrac1{12} &\sum\limits_{m=4}^{n-8} \sum\limits_{l=4}^{n-m-4} f_\bullet{}_{\mu\nu\rho} f_\bullet{}_{\sigma\tau\lambda}\, h^{(m)}_{\bullet\bullet}{}^{\mu\sigma} h^{(l)}_{\bullet\bullet}{}^{\nu\tau} h^{(n-m-l)}_{\bullet\bullet}{}^{\rho\lambda}\,.
\end{align}
Here, for brevity of notation, we used $\bullet$ in front of some coefficients. This just means that, when summing over $+$ and $-$ components of the respective fields, an appropriate sign will appear in front of the overall coefficient.
Note that this form of the action matches \eqref{eqn:action} only up to a constant. It arises from the terms with only $h^{(0)} = \widetilde{\kappa}^{-1}$ in the potential, which combine to $\tfrac16 ( f_-{}_{\mu\nu\rho} f_-{}^{\mu\nu\rho} - f_+{}_{\mu\nu\rho} f_+{}^{\mu\nu\rho} )$, while all terms linear in the higher orders $h^{(n)}$ cancel. This formally infinite constant would act like a cosmological constant. We remove it by subtracting it from the Lagrangian in \eqref{eqn:action}. This is compatible with T-duality, because $\sqrt{-g} e^{-2\phi}$ is invariant under O($d$,$d$) transformations.

Despite the simple form of \eqref{eq:expandedL}, the recursive nature of the expansion will result in a large number of contributions to the action at higher orders. Furthermore, to match with existing results in the literature, various field redefinitions have to be taken into account. As we have explained in subsection \ref{sec:identification}, we already have a freedom in choosing the explicit form of $\Omegat^{(3)}_{ijk}$ in \eqref{eq:Omegat3}. For example, by using \eqref{eq:OmegapmintermsofOmega} it can be rewritten as
\begin{align}\label{eq:Omega3bos}
    \Omegat^{(3)}_{ijk} \simeq  &- \tfrac{3}{2} (a - b) \left( \Omega_{ijk} - \tfrac14 \nabla_{[i} H_j{}^{lm} H_{k]lm} \right)\nn\\
    &- \tfrac{3}{4} (a + b) \left( H_{lm[i} R_{jk]}{}^{lm} - \tfrac16 H_{il}{}^m H_{jm}{}^n H_{kn}{}^l \right)\,.
\end{align}
In this form, we clearly see that for the bosonic string, where $a=b$, the Chern-Simons three-form $\Omega_{ijk}$ drops out. Then the action can be written immediately in a Lorentz covariant form. On the other hand, for the heterotic string with $b=0$, a convenient choice is to keep
\begin{equation}\label{eq:Omega3hetBdR}
    \Omegat^{(3)}_{ijk} = - \frac{3 a}2 \Omega^{(-)}_{ijk}
\end{equation}
to match with \cite{Bergshoeff:1989de} or expand
\begin{equation}\label{eq:Omega3hetGarousi}
    \Omegat^{(3)}_{ijk} \simeq \frac{3 a}4 \left( 
        \overline{H}_{[i}{}^{l m} R_{j k] m l} - \tfrac{1}{2} \nabla_{[i} \overline{H}_{j}{}^{l m} \overline{H}_{k] m l} + \tfrac16 \overline{H}_{i l}{}^m \overline{H}_{j m}{}^n \overline{H}_{k n}{}^l
    \right)
\end{equation}
with
\begin{equation}
    \overline{H}_{ijk} = H_{ijk} - \frac{3 a}2 \Omega_{ijk}
\end{equation}
to make contact with \cite{Pahlavan:2026drq}. The last choice is the most subtle one, because it mixes different orders of derivatives. Therefore, the superscript $(n)$ now denotes terms with \emph{at least} $n$ derivatives. To be agnostic to all these different possibilities, it would be good to have a universal action which only needs to be adapted to the specific choice of either \eqref{eq:Omega3bos}, \eqref{eq:Omega3hetBdR}, or \eqref{eq:Omega3hetGarousi} in the last steps. This goal can be achieved by setting
\begin{equation}
    \Omegat^{(3)}_{ijk} = 0
\end{equation}
in the action and replacing the $H$-flux with a modified quantity
\begin{equation}
    H_{ijk} \rightarrow \widetilde{H}_{ijk}
\end{equation}
in the full expansion (meaning also in the definition of $R^{(\pm)}_{ijkl}$). $\widetilde{H}_{ijk}$ will contain all the terms sourced by $\Omegat^{(3)}_{ijk}$ once expanded at the end of the procedure. This will result in a situation which is very close to the original identification by Bergshoeff and de Roo \cite{Bergshoeff:1988nn,Bergshoeff:1989de}, giving rise to the recursive relation
 \begin{align}\label{eq:HtildeExpanded}
    \widetilde{H}^{(n)}_{ijk} \simeq
        &-\tfrac{3}{4} \widetilde{H}^{(n-2)}_{[i}{}^{lm} \Big( a R^{(-)}_{jk]lm} + b R^{(+)}_{jk]lm} \Big)\nn\\
        &+\tfrac{3}{8} (a-b) \sum\limits_{\substack{p=3\\ p\ \mathrm{odd}}}^{n-4} \widetilde{H}^{(p)}_{[i}{}^{lm}  \nabla_j \widetilde{H}^{(n-p-1)}_{k]lm} \nn\\
        &- \tfrac{3}{8} (a+b) \sum\limits_{\substack{p=3\\ p\ \mathrm{odd}}}^{n-4} \widetilde{H}^{(p)}_{[i}{}^{lm} \Big( \tfrac{1}{2} \widetilde{H}^{(1)}{}_{j|l}{}^e \widetilde{H}^{(n-p-1)}_{|k]em}  -  \tfrac{1}{2} \widetilde{H}^{(1)}{}_{j|m}{}^e \widetilde{H}^{(n-p-1)}_{|k]el} \Big) \nn\\
        &+\tfrac{1}{8}(a+b) \sum\limits_{\substack{p=3\\ p\ \mathrm{odd}}}^{n-3}\sum\limits_{\substack{q=3\\ q\ \mathrm{odd}}}^{n-p-3} \widetilde{H}^{(p)}_{[i|l}{}^m \widetilde{H}^{(q)}_{|j|m}{}^o \widetilde{H}^{(n-p-q)}_{|k]o}{}^l\,,
\end{align}
for $n>3$. In seeding it, we have two different choices:
\begin{enumerate}
    \item  We should take
    \begin{equation}\label{eq:seedHt1}
        \widetilde{H}^{(1)}_{ijk} = H_{ijk}\,
        \qquad \text{and} \qquad
        \widetilde{H}^{(3)}_{ijk} = \Omegat^{(3)}_{ijk}\,
    \end{equation}
    for \eqref{eq:Omega3hetBdR} or \eqref{eq:Omega3bos}. The former gives rise to
    \begin{equation}\label{eq:HtildeBdR}
        \begin{aligned}
            \widetilde{H}_{ijk} = {}& H_{ijk} - \frac{3 a}{2} \Omega_{ijk}^{(-)} + \frac{9 a^2}{8} R^{(-)}_{[ij|}{}^{lm} \Omega^{(-)}_{lm|k]} \\
            & - \frac{9 a^3}{32} \Big( R^{(-)}_{[ij|}{}^{lm} R^{(-)}_{lm}{}^{np} \Omega^{(-)}_{np|k]} + 2 R^{(-)}_{[ij|}{}^{lm} R^{(-)}_{m|k]}{}^{np} \Omega^{(-)}_{npl} \\
            & \qquad - 3 \Omega^{(-)}_{[i}{}^{lm} \nabla_j \Omega^{(-)}_{k]lm} + 3 \Omega^{(-)}_{[i}{}^{lm} H_{j|l}{}^e \Omega^{(-)}_{|k]em} \Big) + \mathcal{O}(a^4)\,,
        \end{aligned}
    \end{equation}
    while the latter results in
    \begin{equation}\label{eq:HtildeBos}
        \begin{aligned}
            \widetilde{H}_{ijk} = {}& H_{ijk} + \Omegat^{(3)}_{ijk} - \frac{3 a}{2} R^{\mathrm{S}}_{[ij|}{}^{lm} \Omegat^{(3)}_{lm|k]} \\
            & + \frac{3 a^2}{4} \Big( R^{\mathrm{S}}_{[ij|}{}^{lm} R^{\mathrm{S}}_{lm}{}^{np} \Omegat^{(3)}_{np|k]} + 2 R^{\mathrm{S}}_{[ij|}{}^{lm} R^{\mathrm{S}}_{m|k]}{}^{np} \Omegat^{(3)}_{npl} \Big) \\
            & - \frac{3 a}{4} \Omegat^{(3)}_{[i}{}^{lm} H_{j|l}{}^e \Omegat^{(3)}_{|k]em} + \mathcal{O}(a^4)\,,
        \end{aligned}
    \end{equation}
    with $R^{\mathrm{S}}_{ijkl} = \tfrac12 (R^{(-)}_{ijkl} + R^{(+)}_{ijkl}) = R_{ijkl} + \tfrac12 H_{[i|k}{}^m H_{|j]ml}$ and $\Omegat^{(3)}_{ijk}$ from \eqref{eq:Omega3bos},
    after setting $b=a$.
    \item To compare with the action presented in \cite{Pahlavan:2026drq}, one has instead to take
    \begin{equation}\label{eq:garousichoice}
        \widetilde{H}^{(1)}_{ijk} = \overline{H}_{ijk}\,
        \qquad \text{and} \qquad
        \widetilde{H}^{(3)}_{ijk} = \Omegat^{(3)}_{ijk}\,.
    \end{equation}
    This choice will leave us with
    \begin{equation}\label{eq:HtildeGarousi}
        \begin{aligned}
            \widetilde{H}_{ijk} = {}& \overline{H}_{ijk} + \Omegat^{(3)}_{ijk} - \frac{3 a}{4} \overline{R}^{(-)}_{[ij|}{}^{lm} \Omegat^{(3)}_{lm|k]} \\
            & + \frac{3 a^2}{16} \Big( \overline{R}^{(-)}_{[ij|}{}^{lm} \overline{R}^{(-)}_{lm}{}^{np} \Omegat^{(3)}_{np|k]} + 2 \overline{R}^{(-)}_{[ij|}{}^{lm} \overline{R}^{(-)}_{m|k]}{}^{np} \Omegat^{(3)}_{npl} \Big) \\
            & + \frac{3 a}{8} \Omegat^{(3)}_{[i}{}^{lm} \nabla_j \Omegat^{(3)}_{k]lm} - \frac{3 a}{8} \Omegat^{(3)}_{[i}{}^{lm} \overline{H}_{j|l}{}^e \Omegat^{(3)}_{|k]em} + \mathcal{O}(a^4)\,,
        \end{aligned}
    \end{equation}
    where $\overline{R}^{(-)}_{ijkl}$ denotes $R^{(-)}_{ijkl}$ with $H$ replaced by $\overline{H}$, and $\Omegat^{(3)}_{ijk}$ is given by \eqref{eq:Omega3hetGarousi}. 
\end{enumerate}

\section{Comparison with the literature}\label{sec:comparison}
Now that we have discussed the procedure in full detail, we are ready to compare our results with the relevant literature. In appendix \ref{sec:AandPis}, we present the auxiliary fields $A_i^{(n)\alpha}$ and $\Pi^{(n)\alpha\beta}$ up to $n=4$. The action at order $\alpha'^3$ additionally requires $A_i^{(5)\alpha}$, which follows from the same recursion.
The leading order part of our Lagrangian was already written in \eqref{eq:2derivLagr}. For the next orders we get
\begin{equation}
    \Lc^{(4)} = - \tfrac{a}{8} R^{(-)}_{ijkl} R^{(-)ijkl} - \tfrac{b}{8} R^{(+)}_{ijkl} R^{(+)ijkl}\,,
\end{equation}
and
\begin{align}\label{eq:L6explicit}
    \Lc^{(6)} = {}& a^2 \Bigl(
        \tfrac18 \Rm_{jklm;i} \Rm[iklm;j]
      - \tfrac18 \Rm_{jklm;i} \Rm[jklm;i] \nn\\
    &\qquad - \tfrac38 \widetilde{H}_{ijk} R^{(-)i}{}_{lmn} \Rm[klmn;j]
      - \tfrac18 \widetilde{H}_{ijk} \widetilde{H}^{ij}{}_{l} R^{(-)k}{}_{mnp} R^{(-)lmnp} \nn\\
    &\qquad + \tfrac14 R^{(-)}_{ijkl} R^{(-)i}{}_{m}{}^{k}{}_{n} R^{(-)jmln}
      + \tfrac18 R^{(-)}_{ijkl} R^{(-)ik}{}_{mn} R^{(-)jlmn} \Bigr) \nn\\
    & + a b \Bigl(
      - \tfrac1{16} \Rp_{jk\ul{lm};i} \Rp[jk\ul{lm};i]
      + \tfrac18 R^{(-)}_{ijkl} R^{(+)ij}{}_{mn} R^{(+)klmn} \nn\\
    &\qquad + \tfrac16 R^{(+)}_{ijkl} R^{(+)i}{}_{m}{}^{k}{}_{n} R^{(+)jmln} \Bigr) + \dots\,.
\end{align}
Here, we use the notation for derivatives from \eqref{eq:underline}. The dots denote the terms with $b^2$. They do not have to be computed separately, because they follow from the $a^2$ terms by the parity flip \eqref{eq:mirror} described in section \ref{sec:intro}.
For the mixed terms, this symmetry holds up to Bianchi identities, integration by parts, and field redefinitions. At the next order, $\alpha'^3$, the expansion is much longer. Therefore, we present its explicit form in appendix \ref{sec:alpha3action}, where we again restrict the discussion to the terms with more powers of $a$ than of $b$. In section \ref{sec:simpleaction}, furthermore, we will employ field redefinitions to bring the result into a much more compact form, as already anticipated in equation \eqref{eq:finalaction}.

\subsection{Equivalence between higher order Lagrangians}
To match with the results in the literature we have to take into account some subtleties. The procedure we take goes as follows:
\begin{enumerate}
    \item We start from the Lagrangian provided by the $\alpha'$-bootstrap up to order $n$;
    \item Then we substitute $\widetilde{H}_{ijk}$, if necessary, according to the results we want to match. We call the $n$\textsuperscript{th} order of the resulting Lagrangian $\Lc^{(n)}_{\text{boot}}$. The relevant reference Lagrangians $\Lc_{\text{ref}}^{(n)}$ we want to compare to (up to $\alpha'^3$) are the ones describing
    \begin{enumerate}
        \item Heterotic strings in the scheme of Bergshoeff and de Roo \cite{Bergshoeff:1989de}. Their action is already written in terms of $\widetilde{H}_{ijk}$, and \eqref{eq:HtildeBdR} reproduces their definition of it up to $\mathcal{O}(a^2)$, the order given there. Therefore, no substitution is needed in this case.
        \item Bosonic strings in either the Metsaev--Tseytlin or the Meissner scheme \cite{Ameri:2025bei}, with $\widetilde{H}_{ijk}$ given by \eqref{eq:HtildeBos}.
        \item Again heterotic strings in the schemes suggested by Ameri, Garousi and Pahlavan \cite{Pahlavan:2026drq}, with $\widetilde{H}_{ijk}$ given by \eqref{eq:HtildeGarousi}. There are two of them, which in analogy with the bosonic string are named after Metsaev--Tseytlin and Meissner.
    \end{enumerate}
\end{enumerate}
Now the subtle point. The two Lagrangians $\Lc^{(n)}_{\text{boot}}$ and $\Lc_{\text{ref}}^{(n)}$ are considered to be equivalent if they match up to
\begin{itemize}
    \item Bianchi identities,
    \item integration by parts, and
    \item field redefinitions.
\end{itemize}
It is clear, then, that we have to deal with some redundancies. A general approach to this problem was suggested in \cite{Garousi:2019cdn}, and we follow it with some additional refinements. The procedure goes as follows:
\begin{enumerate}[resume]
    \item We construct a basis at $n$ derivatives for the most general Lagrangian $\Lc^{(n)}$ by taking into account all the possible full contractions of the fundamental quantities
    \begin{equation}\label{eq:buildingblocks}
        R_{ijkl}\,,\,H_{ijk}\,,\,\nabla_i \phi\,,
        \qquad \text{and their covariant derivatives}\,.
    \end{equation}
     All the terms which arise in this way are further classified as even or odd according to their $B$-parity
    \begin{equation}
        R_{ijkl} \rightarrow R_{ijkl}\,, \qquad
        H_{ijk} \rightarrow - H_{ijk}\,, \qquad
        \phi \rightarrow \phi\,, \qquad \text{and} \qquad
        \nabla_i \rightarrow \nabla_i\,.
    \end{equation}
    \item Then one notices that all the possible integrations by parts with $n$ derivatives are generated by vectors $J^{(n-1)i}$ through
    \begin{equation}
        \int \dd^d x \sqrt{-g} \nabla_i \Bigl( e^{-2\phi} J^{(n-1)i} \Bigr)=\int \dd^d x \sqrt{-g} e^{-2\phi} \mathcal{J}^{(n)}\,.
    \end{equation}
    \item\label{item:fieldredef} Next, one considers the field redefinitions for the metric, $B$-field, and dilaton. All of them are again expanded in derivatives and are denoted by $\delta g^{(n)}{}_{ij}$, $\delta B^{(n)}{}_{ij}$, and $\delta\phi^{(n)}$. Their effect on the action is captured by the Taylor-like expansion
    \begin{equation}\label{eq:TaylorAction}
        \sum_{m=1}^{\tfrac{n}{2}-1}\frac{1}{m!}
        \sum_{r_1,\dots,r_m\ge 1}^{R\equiv r_1+\cdots+r_m\le \tfrac{n}{2}-1}
        \sum_{\Psi_1,\dots,\Psi_m\in\{g,B,\phi\}}
        \frac{\delta^m \mathcal{S}^{(n-2R)}}{\delta \Psi_1\cdots\delta \Psi_m}
        \prod_{a=1}^{m}\delta \Psi_a^{(2r_a)}  = \int \dd^d x \sqrt{-g} e^{-2\phi} \mathcal{K}^{(n)}\,,
    \end{equation}
    where we introduced $\Psi$ as a placeholder for the physical fields. Furthermore, we suppressed the contractions of target space indices, keeping in mind that at each order $n$ we consider all the possible contractions of the fields \eqref{eq:buildingblocks} for the respective variations.
    \item Lastly, we have to take into account the Bianchi identities for
    \begin{enumerate}
        \item The Riemann tensor, and the ordering of nested covariant derivatives. Following \cite{Garousi:2019cdn}, we do this by evaluating all quantities in a locally inertial frame, where derivatives commute and Bianchi identities are automatically satisfied. To streamline our computations further, we define a canonical order for covariant derivatives and use it during the construction of all basis elements. For terms whose derivatives are not in this order, we reorder them introducing the required Riemann tensors. This procedure allows us to keep the basis size minimal as can be seen from table~\ref{tab:basis}.
        \item\label{item:HBianchi} The $H$-flux,
        \begin{equation}
            4\partial_{[i} H_{jkl]}=0\,, 
        \end{equation}
        which is implemented by expanding it in terms of derivatives of the $B$-field.
    \end{enumerate}
    We denote the combinations of monomials which vanish due to all these Bianchi identities by $\mathcal{B}^{(n)}$.
\end{enumerate}
\begin{table}[th]
    \centering\begin{tabular}{c|c|c|c|c|c|c|c|c}
        order $n$ & parity & $\mathcal{L}^{(n)}$ & $J^{(n-1)i}$ & $\delta g^{(n-2)}{}_{ij}$ & $\delta B^{(n-2)}{}_{ij}$ & $\delta \phi^{(n-2)}$ & $\mathcal{B}^{(n)}$ & indep. \\
        \hline
        2 & even & 4 & 1 & -- & -- & -- & 0 & 3 \\
          & odd  & 0 & 0 & -- & -- & -- & 0 & 0 \\
        \hline
        4 & even & 38 & 12 & 8 & 2 & 4 & 7 & 8 \\
          & odd  & 4 & 2 & 2 & 4 & 0 & 4 & 0 \\
        \hline
        6 & even & 519 & 225 & 113 & 56 & 38 & 202 & 60 \\
          & odd  & 208 & 126 & 60 & 75 & 4 & 145 & 13 \\
        \hline
        8 & even & 12938 & 6990 & 2889 & 2129 & 519 & 7674 & 872 \\
          & odd  & 9704 & 5810 & 2337 & 2370 & 208 & 6808 & 477 \\
    \end{tabular}
    \caption{Number of elements which contribute to relevant quantities at different orders and parity. In the last column, we show the number of independent terms in the Lagrangian after removing all redundancies. These numbers match with the results in the literature \cite{Garousi:2019cdn,Garousi:2019mca,Garousi:2020lof,Gholian:2023kjj,Garousi:2023kxw,Garousi:2024rzh,Ameri:2025bei,Pahlavan:2026drq}.}\label{tab:basis}
\end{table}

At this point, a second subtlety has to be noted. For points \ref{item:fieldredef} and \ref{item:HBianchi}, the original procedure of \cite{Garousi:2019cdn} has to be extended slightly if using the composite quantities $\widetilde{H}_{ijk}$ or $\overline{H}_{ijk}$ instead of $H_{ijk}$. This is necessary for heterotic strings, while for bosonic ones the two terms can always be expanded in terms of the standard $H$-flux. If we impose their Bianchi identities
\begin{align}
    4 \partial_{[i} \widetilde{H}_{jkl]} &= \frac{3 a}2 R^{(-)}_{[ij}{}^{mn} R^{(-)}_{kl]mn}\,, \\
    4 \partial_{[i} \overline{H}_{jkl]} &= \frac{3 a}2 R_{[ij}{}^{mn} R_{kl]mn}\,,
\end{align}
on an action with $(n-2)$ derivatives, we generate corrections to the action starting from $n$ derivatives. For later use, we call the combinations of monomials that vanish due to these new identities $\mathcal{H}^{(n)}$.

Moreover, we have to consider their variations with respect to the $B$-field and metric. Instead of the standard
\begin{align}
    \delta H_{ijk} &= 3 \partial_{[i} \delta B_{jk]}\,,
\intertext{one has to use}
    \delta \widetilde{H}_{ijk} &\simeq 3 \partial_{[i} \delta B_{jk]} - \frac{3a}{2} \Bigl( \nabla_m \delta g_{[i|n|} - \frac12 \widetilde{H}_{[i|m}{}^l \delta g_{ln} \Bigr) R^{(-)}_{|jk]}{}^{mn} \nonumber \\
    &\quad - \frac{3a}{4} \Bigl( \nabla_{[i|} \delta B_{mn} + 2 \nabla_m \delta B_{n|i|} \Bigr) R^{(-)}_{|jk]}{}^{mn} + \mathcal{O}(a^2) \,, \\
    \delta \overline{H}_{ijk} &\simeq 3 \partial_{[i} \delta B_{jk]} - \frac{3a}{2} \nabla_m \delta g_{[i|n|} R_{|jk]}{}^{mn}\,,
\end{align}
in the expansion \eqref{eq:TaylorAction}. The equivalence $\simeq$ means that the expressions hold up to exact forms that can be reabsorbed into a redefinition of $\delta B_{ij}$. While the variation of $\overline{H}_{ijk}$ is exact, the $\widetilde{H}_{ijk}$'s one only holds to first order in $a$, because $R^{(-)}_{ijkl}$ depends on $\widetilde{H}_{ijk}$ itself. However, for our purpose of comparing with \cite{Bergshoeff:1989de}, the leading order is sufficient.
\begin{enumerate}[resume]
    \item Finally, we can gather all the previous contributions and schematically write
        \begin{equation}\label{eq:check}
            \Lc^{(n)}_{\text{boot}}-\Lc^{(n)}_{\text{ref}}=\mathcal{J}^{(n)} + \mathcal{K}^{(n)} + \mathcal{B}^{(n)} + \mathcal{H}^{(n)}\,.
        \end{equation}
    If there is at least one solution to this equation, then $\Lc^{(n)}_{\text{boot}}$ and $\Lc^{(n)}_{\text{ref}}$ are equivalent up to Bianchi identities, integration by parts, and field redefinitions.
    Notice that, in general, there might be more than a single solution, indicating some freedom in fixing the field redefinitions.
    To get a gist of how the complexity of the procedure scales for the first few orders, and to compare with the minimal number of independent terms in the Lagrangian after removing all the redundancies, the reader may again refer to table \ref{tab:basis}. 
\end{enumerate}

\subsection{Match with the literature}
We have now all the required tools to compare with the results from the literature. At this point, we should stress again that we drop all the terms proportional to $\zeta(3)$. Furthermore, for the heterotic case, we do not consider the heterotic Yang-Mills contributions. We were informed by Yuho Sakatani that an extension of the $\alpha'$-bootstrap procedure that includes the latter will soon be published \cite{YuhoUpcoming}.

Let us start with \cite{Bergshoeff:1989de}. This reference uses some non-standard conventions for the leading Lagrangian. Therefore, we first have to apply the field redefinitions \cite{Chemissany:2007he}
\begin{equation}
    \phi_{\text{BdR}}^{-3} = e^{-2\phi}\,, \quad
    R(\omega)_{\text{BdR}} = - R\,, \quad
    H_{\text{BdR}} = - \tfrac{1}{3\sqrt{2}} \widetilde{H}\,,
    \quad \text{and} \qquad
    R(\Omega_-)_{\text{BdR}} = - R^{(-)}\,,
\end{equation}
in combination with the parameter
\begin{equation}
    \alpha_{\text{BdR}} = \tfrac{a}{4}\,,
\end{equation}
and a global rescaling of its Lagrangian by two. After these transformations, the Lagrangian given in the appendix A of \cite{Bergshoeff:1989de} becomes\footnote{Neglecting the Yang-Mills terms.}
\begin{align}
    \Lc^{(4)}_{\text{ref}} &= - \tfrac{a}{8}  
    R^{(-)}_{ijkl} R^{(-)ijkl}\,, \nn \\
    \Lc^{(6)}_{\text{ref}} &= 0\,,  \nn \\\label{eq:BdRresult}
    \Lc^{(8)}_{\text{ref}} &= \tfrac{a^3}{64} \bigl( 3\, T^{(-)}_{ijkl} T^{(-)ijkl} + T^{(-)}_{ij} T^{(-)ij} \bigr)\,,
\end{align}
with $T^{(-)}_{ijkl}$ and $T^{(-)}_{ij}$ from \eqref{eq:defPT}. 
We find a perfect match with the $\alpha'$-bootstrap results starting from \eqref{eq:HtildeBdR} and applying the procedure from the last subsection.

For the bosonic string, we first verified that the actions from \cite{Ameri:2025bei}, which are given in two different schemes, are the same. Therefore, we only need to compare our new action with one of them. We chose the one in the Metsaev--Tseytlin scheme. Its Lagrangian only contains parity even terms and matches our results starting from \eqref{eq:HtildeBos}.

To compare with the last case, namely \cite{Pahlavan:2026drq}, we have to start from \eqref{eq:HtildeGarousi} and to take into account that this reference uses a $B$-field with opposite sign to ours. Hence, we have to flip 
\begin{equation}
    B_{ij} \rightarrow - B_{ij}\,,
\end{equation}
and with it $\overline{H}_{ijk}$. Their action in the Metsaev--Tseytlin scheme immediately matches ours. In the Meissner scheme, however, we found some misprints:
\begin{itemize}
    \item At $\alpha'^2$, the last two indices of the Riemann tensor in the contraction
    \begin{equation*}
        H^{\alpha\beta\gamma} H^{\delta\epsilon\epsilon'} R_{\gamma\epsilon\mu\epsilon'} \nabla_\beta H_{\alpha\delta}{}^\mu
    \end{equation*}
    have to be swapped, and
    \item three coefficients of the even part disagree with the original result found in \cite{Garousi:2023kxw}.
    \item At $\alpha'^3$, the terms odd in $\overline{H}_{ijk}$ have to change their sign, because they are obtained using the convention $\hat{H} = H + \tfrac32 \alpha' \Omega$ from \cite{Garousi:2023kxw}.
\end{itemize}
After correcting these typos, both schemes are equivalent and perfectly match our result.

\subsection{Simplifying the action}\label{sec:simpleaction}
Although the actions we obtained match the expressions in the literature, the eight-derivative one \eqref{eq:L8explicit} is still very cumbersome. Fortunately, there is a way to simplify it before the full expansion is performed. 

We start with the heterotic string. In this case we deal with simpler expressions compared to the full bi-parametric ones, that still illustrate all the conceptual steps. After that, we will generalize the discussion to the complete case.
Setting $b=0$, $\kappa_+$ vanishes, and with it all the contributions from $\Pi_{\pm\mp}$ and $A_-{}_i{}^{\la\sigma\tau\ra}$. Thus, the action \eqref{eqn:action} reduces to
\begin{equation}\label{eq:hetaction}
    \Lc = R + 4 \nabla_i \phi \nabla^i \phi - \tfrac1{12} \widehat{H}_{ijk} \widehat{H}^{ijk} - \tfrac14 \kappa_-{}_{\alpha\beta} F_-{}_{ij}{}^\alpha F_-{}^{ij\beta}\,.
\end{equation}
Instead of expanding it in derivatives as we did before, we split the indices $\alpha$ and $\beta$ just once. Note that this result is still valid to all orders as all contributions from $A_-{}_{i\la jk\ra}$ combine with the spin connection into
\begin{equation}
    \omega^{(-)}_{ijk}=\omega_{ijk}-\tfrac12 \widehat{H}_{ijk}\,.
\end{equation}
Therefore, we understand all the quantities below as having the $H$-flux substituted by $\widehat{H}$. The remaining components of the identification \eqref{eq:identificationcomponents} result in
\begin{align}\label{eq:FidentSimp}   
    F_-{}_{ij\la kl\ra} &= - R^{(-)}_{ijkl} + \tfrac{a}4 \left( P^{(-)}_{ikjl} - P^{(-)}_{jkil} \right)\,, \nn \\
    F_-{}_{ij\la k}{}^{\sigma\ra} &= - \tfrac1{\sqrt{2}} D^{(+)}_k F_-{}_{ij}{}^\sigma\,,  \nn \\
    F_-{}_{ij}{}^{\la\sigma\tau\ra} &= \tfrac12 \left( F_-{}_{ik}{}^\sigma F_-{}_j{}^{k\tau} - F_-{}_{jk}{}^\sigma F_-{}_i{}^{k\tau} \right)\,, 
\end{align}
where $D^{(+)}$ is the gauge covariant derivative which acts as $\nabla^{(+)}$ on the indices $i$ and $j$, but differs from the latter in its action on the gauge index $\sigma$, where the full connection $A_-$ enters. After splitting $\sigma$, this amounts to acting with $\nabla^{(-)}$ and considering additional contributions from the components $A_-{}_{i\la j}{}^{\sigma\ra}$. Note that the second identification in \eqref{eq:FidentSimp} was simplified by using Bianchi identities. Furthermore, we introduced the quantity
\begin{equation}\label{eq:defPallorders}
    P^{(-)}_{ijkl} = \tfrac2a \kappa_-{}_{\sigma\tau} F_-{}_{ij}{}^\sigma F_-{}_{kl}{}^\tau = R^{(-)}_{ij}{}^{mn} R^{(-)}_{klmn} + \mathcal{O}(a)\,.
\end{equation}
It extends the definition in \eqref{eq:defPT} to higher orders, and the same holds for $T^{(-)}_{ijkl}$ and $T^{(-)}_{ij}$, which are used to write the action \eqref{eq:BdRresult} of \cite{Bergshoeff:1989de}. Together with \eqref{eq:splitkappa}, we obtain
\begin{equation}\label{eq:hetonesplit}
    \begin{aligned}
        \kappa_-{}_{\alpha\beta} F_-{}_{ij}{}^\alpha F_-{}^{ij\beta} = a \Big( & \tfrac12 F_-{}_{ij\la kl\ra} F_-{}^{ij\la kl\ra} + \tfrac12 \kappa_-{}_{\sigma\tau} D^{(+)}_k F_-{}_{ij}{}^\sigma D^{(+)k} F_-{}^{ij\tau} \\
        & + f_-{}_{\alpha\beta\gamma} F_-{}_{ij}{}^\alpha F_-{}^i{}_k{}^\beta F_-{}^{jk\gamma} + \tfrac{a^2}{16} T^{(-)}_{ij} T^{(-)ij} - \tfrac{a^2}{16} P^{(-)}_{ikjl} P^{(-)jkil} \Big)\,.
    \end{aligned}
\end{equation}
In the second term, we now use the Bianchi identity $D_{[i} F_{jk]}{}^\sigma = 0$ and integrate by parts. This cancels the cubic term, and only two kinds of contributions remain. The first ones are proportional to
\begin{equation}\label{eq:heteoms}
    \begin{aligned}
        \Ec_i{}^\alpha &= D^j F_-{}_{ji}{}^\alpha - 2 \nabla^j \phi\, F_-{}_{ji}{}^\alpha - \tfrac12 \widehat{H}_i{}^{jk} F_-{}_{jk}{}^\alpha\,, \qquad \text{and} \\
        \Ec_{ij} &= R_{ij} + 2 \nabla_i \nabla_j \phi - \tfrac14 \widehat{H}_{ikl} \widehat{H}_j{}^{kl}\,,
    \end{aligned}
\end{equation}
while the second ones are quartic in $F_-$. In contrast to $D^{(+)}_i$, the gauge covariant derivative $D_i$ in $\Ec_i{}^\alpha$ and in the Bianchi identity above acts with the torsion-free connection on target space indices. $\Ec_{ij}=0$ is the leading order field equation for the metric, and $\Ec_i{}^\alpha$ the one for the gauge field $A_i{}^\alpha$. Like the former, the latter vanishes on-shell by the lemma of Bergshoeff and de Roo \cite{Bergshoeff:1989de}.

For $\widehat{H}$ we proceed in the same way. It contains the Chern-Simons form of the full connection $A_-$. Splitting the gauge indices once, the components $A_-{}_{i\la jk\ra}$ give rise to the Chern-Simons form of $\omega^{(-)}$, which combines with $H$ into $\widetilde{H}$. All the other components only contribute with covariant terms, which can be treated like the ones above. Strictly speaking, the torsion of $\omega^{(-)}$ is still $\widehat{H}$ instead of $\widetilde{H}$ at this point. But by the lemma of Bergshoeff and de Roo, changing it results only in terms proportional to the field equations. Hence, we eventually find
\begin{equation}\label{eq:hetremovable}
    \begin{aligned}
        \Lc \simeq {}& R + 4 \nabla_i \phi \nabla^i \phi - \tfrac1{12} \widetilde{H}_{ijk} \widetilde{H}^{ijk} - \tfrac{a}8 R^{(-)}_{ijkl} R^{(-)ijkl} \\
        & - \tfrac{a}4 \Big[ \kappa_-{}_{\alpha\beta} \Ec_i{}^\alpha \Ec^{i\beta} + \tfrac{a}2 \big( \Ec_{ij} + \tfrac{a}4 T^{(-)}_{ij} \big) T^{(-)ij} \Big]\\
        & + \tfrac{a^3}{64} \Big( 3\, T^{(-)}_{ijkl} T^{(-)ijkl} + T^{(-)}_{ij} T^{(-)ij} \Big) + \mathcal{O}(a^4)\,,
    \end{aligned}
\end{equation}
after taking into account $4 \nabla_{[i} \widehat{H}_{jkl]} = \tfrac{3 a}2 T^{(-)}_{ijkl}$. The combination $\Ec_{ij} + \tfrac{a}4 T^{(-)}_{ij}$ is the field equation of the metric including its first $\alpha'$-correction. Hence, the bracket in the second line can be removed by field redefinitions. In contrast, the one in the third line remains, because it starts at order $a^3$. This explains why all the terms at order $a^2$ can be removed, while at the next order exactly the quartic ones found in \eqref{eq:BdRresult} survive.

For the full bi-parametric deformation we have a second copy of the previous terms arising from the parity flip \eqref{eq:mirror}. It exchanges
\begin{equation}
    P^{(-)}_{ijkl} \leftrightarrow P^{(+)}_{ijkl} = - \tfrac2b \kappa_+{}_{\sigma\tau} F_+{}_{ij}{}^\sigma F_+{}_{kl}{}^\tau\,, \qquad T^{(-)}_{ijkl} \leftrightarrow T^{(+)}_{ijkl}\,, \qquad T^{(-)}_{ij} \leftrightarrow T^{(+)}_{ij}\,.
\end{equation}
Additionally, there are mixed terms which contain $\Pi_{+-}$. Up to eight derivatives, each of them is linear in at least one of the parameters $a$ and $b$. Therefore, it is sufficient to compute them to first order in $\kappa_+$ because all the others follow from the parity flip \eqref{eq:mirror}. If we write $\Pi^{\mu\alpha}$ instead of $\Pi_{+-}{}^{\mu\alpha}$ and abbreviate $[ \Pi^\alpha, \Pi^\beta ]^\mu := f_+{}_{\nu\rho}{}^\mu\, \Pi^{\nu\alpha} \Pi^{\rho\beta}$, the action \eqref{eqn:action} gives rise to
\begin{equation}\label{eq:LPi}
    \begin{aligned}
        \Lc_\Pi = {}& F_-{}_{ij\alpha} F_+{}^{ij}{}_\mu \Pi^{\mu\alpha} + \tfrac12 \kappa_+{}_{\mu\nu} F_-{}_{ij\alpha} F_-{}^{ij}{}_\beta \Pi^{\mu\alpha} \Pi^{\nu\beta} + D_i \Pi^{\mu\alpha} D^i \Pi_{\mu\alpha} \\
        & + \tfrac43 f_-{}_{\alpha\beta\gamma} f_+{}_{\mu\nu\rho} \Pi^{\mu\alpha} \Pi^{\nu\beta} \Pi^{\rho\gamma} + \kappa_+{}_{\mu\nu} [ \Pi^\alpha, \Pi^\beta ]^\mu [ \Pi_\alpha, \Pi_\beta ]^\nu\,.
    \end{aligned}
\end{equation}
Hence, $\Pi^{\mu\alpha}$ behaves like a scalar field which is charged under both sectors of the gauge group. Like for $\Ec_i{}^\alpha$ in \eqref{eq:heteoms}, its field equation is satisfied if the physical fields are on-shell. We are thus allowed to subtract $\tfrac12 \Pi^{\mu\alpha}\, \delta \Lc_\Pi / \delta \Pi^{\mu\alpha}$. This removes all the derivatives of $\Pi^{\mu\alpha}$, and we are left with
\begin{equation}\label{eq:LPionshell}
    \Lc_\Pi \simeq \tfrac12 F_-{}_{ij\alpha} F_+{}^{ij}{}_\mu \Pi^{\mu\alpha} - \tfrac23 f_-{}_{\alpha\beta\gamma} f_+{}_{\mu\nu\rho} \Pi^{\mu\alpha} \Pi^{\nu\beta} \Pi^{\rho\gamma} - \kappa_+{}_{\mu\nu} [ \Pi^\alpha, \Pi^\beta ]^\mu [ \Pi_\alpha, \Pi_\beta ]^\nu\,.
\end{equation}
In contrast to the heterotic string, there are contributions at order $\alpha'^2$ which cannot be removed. They arise from the first two terms after substituting the leading components $F_\pm{}_{ij\la kl\ra} = \pm R^{(\pm)}_{ijkl}$ and $\Pi^\mu{}_{\la kl\ra} = \tfrac12 F_+{}_{kl}{}^\mu$ of the identification \eqref{eq:identificationcomponents}, namely
\begin{equation}\label{eq:Cplus}
    \Cc_+ = a b \Big( \tfrac1{16} R^{(-)}_{ijkl} R^{(+)ij}{}_{mn} R^{(+)klmn} - \tfrac1{12} R^{(+)}_{ijkl} R^{(+)i}{}_m{}^k{}_n R^{(+)jmln} \Big)\,.
\end{equation}
For $H_{ijk}=0$ and $a=b$, these are the cubic terms of the Metsaev--Tseytlin scheme \cite{Ameri:2025bei}. The opposite sector gives rise to $\Cc_-$, obtained from \eqref{eq:Cplus} by \eqref{eq:mirror}. Both agree up to terms which contain $\nabla_{[i} \widetilde{H}_{jkl]}$, and are therefore of higher order. Finally, the last term in \eqref{eq:LPionshell} only contributes from eight derivatives on.

At order $\alpha'^3$, the mixed terms with coefficient $a^2 b$ have three different origins. The first one is when we insert the identification \eqref{eq:identificationcomponents} into \eqref{eq:LPionshell} until only curvatures remain. The second one comes from the corrections to the field equations of the physical fields and the Bianchi identity of $\widetilde{H}_{ijk}$ which we used at lower orders. The third one consists of the terms with one explicit $\widetilde{H}_{ijk}$ arising when we integrate by parts in the presence of torsion. The terms with $a b^2$ follow again from the parity flip \eqref{eq:mirror}.

Combining all the contributions, we find that the action is equivalent to \eqref{eq:finalaction}, which we presented in the introduction. There, $\Lc_a$ contains the term $\tfrac12 \Cc_+$, and its counterpart $\Lc_b$ contains $\tfrac12 \Cc_-$. In summary, all the terms at orders $a^2$ and $b^2$ can be removed, while $\Cc_\pm$ remains at order $a b$. At eight derivatives, we find the quartic terms of \cite{Bergshoeff:1989de} for each of the two sectors, complemented by the mixed terms at orders $a^2 b$ and $a b^2$.

\section{Conclusions and future prospects}\label{sec:conclusions}
Our core message can be summarized in a few sentences:
\begin{center}
The $\alpha'$-bootstrap is a very efficient approach for computing higher-derivative corrections. It has been tested up to $\alpha'^3$, where it perfectly matches the known bosonic and heterotic results (up to $\zeta(3)$ terms). When implemented in a computer algebra system, one might easily go beyond the third order, where little is known in the literature.
\end{center}

Compared to \cite{Gitsis:2026ufz}, we optimized our notation and rewrote all the expressions found there in a way that is easy to implement in a computer algebra system. At a first glance, one might think that this is a minor improvement. But while working with the identification, one reaches the conclusion that it quickly becomes too cumbersome to be fully performed on paper, making the use of a computer mandatory. Of course there are multiple ways to do so, and we noticed that their efficiency can vary quite a lot. In the beginning, we only used a recursive splitting of the indices, resulting in a lot of intermediate terms before the expressions collapsed to their final form. Therefore, we switched to the index trees introduced in section~\ref{sec:indextrees}. It is thanks to these refinements that now higher order results are much more accessible.

A second important point is the match with results to order $\alpha'^3$. A lot of the equations involved in the identification contain terms that only become relevant at high orders. In \cite{Gitsis:2026ufz}, for instance, since we pushed the procedure only up to $\alpha'^2$ some of these terms were never tested because they could be fully removed by field redefinitions and integrations by parts. This led to a small mismatch in some signs that still gave us the correct match at $\alpha'^2$, but would have caused problems at the next order\footnote{We are very grateful towards Yuho Sakatani who first pointed out this issue.}. Obtaining a complete match at $\alpha'^3$ means that almost all the terms coming into the iterative expressions are now tested, and the trust in this method to also work for higher orders is very high. In comparison with the BdR identification, no additional terms have to be added by hand at $\alpha'^3$ in our approach. Everything is automatically contained. This feature is shared with the gBdR identification, and there is no reason to believe that the two approaches will give different results. Still, there are two important differences: First, the $\alpha'$-bootstrap further clarifies the underlying algebraic and geometric structures \cite{Gitsis:2024gfb}. Hopefully, this will be useful in understanding other corrections, like the $\zeta(3)$-terms we are still missing. Second, and most important for this work, it is computationally much more efficient.

Finally, we were able to find a very compact form of the action by performing field redefinitions and integration by parts not at the level of the fully expanded action but on a partially expanded one. To our understanding, this is not possible in the gBdR identification, because the gauge indices there cannot be split. Compared to the latter, therefore, the $\alpha'$-bootstrap provides not only a substantial improvement in efficiency, but also in the simplicity of its final expressions.

After having highlighted the main achievements of this work, let us turn to the future prospects and challenges:
\begin{itemize}
    \item A direction we want to pursue is to push the calculations to even higher orders, reaching territories nobody had the chance to explore before.
    \item Another path we are following is to classify all the possible $ad$-invariant choices for $\kappa_{\alpha\beta}$. They correspond to other T-duality compatible deformations of DFT, and their analysis might unveil new interesting classes of theories. One explicit example, involving a different $\kappa_{\alpha\beta}$ in $d=4$, will soon be presented in an upcoming work.
    \item Our formulas can be straightforwardly extended to include terms from the heterotic gauge sector, resulting in several new couplings in the action. It would be very interesting to obtain them from the $\alpha'$-bootstrap.\footnote{We are aware from private communication that Yuho Sakatani is working on this problem \cite{YuhoUpcoming}.}
    \item The elephant in the room is still the $\zeta(2 n + 1)$ towers of corrections. These have been the crux of all the T-duality methods to higher-derivative corrections. As we pointed out, thanks to its clear structure, the $\alpha'$-bootstrap is amenable to be easily generalized and it might help to solve this problem in the future. On this note, a recent work \cite{Hohm:2026bwl} casts some doubts on the no-go theorem \cite{Hsia:2024kpi} which argued against the possibility of a manifestly duality-covariant formulation of these corrections.
    \item A last thing to note is that there is always the possibility of finding more structure in our procedure, that might allow for further simplifications of the action. We have witnessed this already in section~\ref{sec:simpleaction}. But of course this is not a general discussion. This would make the final actions even easier to handle, increasing the efficiency to new unprecedented frontiers.
\end{itemize}
That said, we believe the results we achieved are important in the context of higher-derivative calculations. Furthermore, we are content with the observation that, as shown by the long list presented above, this is a very fertile direction of research and we cannot wait to see what new results it might bring to light.

\subsection*{Acknowledgments}
We would like to thank Yuho Sakatani for many important insights and useful comments on the procedure. He informed us that he is preparing an article \cite{YuhoUpcoming} with a similar scope to ours but also including the gauge sector of the heterotic string. We very much appreciate his openness and support. We are also grateful to Achilleas Gitsis for useful discussions and for his help with the development of the $\alpha'$-bootstrap procedure.
Furthermore, we would like to thank the ``LAIP — Laboratory of AI for Physics'' at the Institute of Theoretical Physics, University of Wrocław for providing access to Anthropic AI models. FH acknowledges financial support by the SONATA BIS grant 2021/42/E/ST2/00304 from the National Science Centre (NCN), Poland.

\subsection*{Note on the use of AI}
In this work, we made use of the AI assistant Claude (Opus 5.5 and 5.6, Anthropic). It helped us to develop and test our computer algebra code, to compare our results with the literature, and to work out the simplified form of the action in section~\ref{sec:simpleaction}. Moreover, it generated the formulas in the appendices from the output of this code, and it assisted in drafting and editing parts of the text. The underlying ideas, the research questions, and the choice of methods are ours. Our final results were checked against the literature, as explained in section~\ref{sec:comparison}, and some intermediate results for the heterotic string also against an independent implementation in Mathematica. We have reviewed all AI-assisted contributions and take full responsibility for the content of this article.

\appendix

\section{Identification of \texorpdfstring{$A^{(n)}$}{A(n)} and \texorpdfstring{$\Pi^{(n)}$}{Π(n)} fields}\label{sec:AandPis}
In this appendix, we present the auxiliary fields which result from the identification in section~\ref{sec:identification} up to the fourth order in derivatives. For the action at order $\alpha'^3$, one also needs $A^{(5)}_\pm$. It is obtained from the same recursion, but we do not present it here because of its length. To suppress all indices, we contract them with the one-forms $\dd x^i$ and the generators $t_{\pm}{}_\mu$ of the Lie algebra from section~\ref{sec:LieAlgebra}, and define
\begin{equation}
    A^{(n)}_{\pm} := A^{(n)}_{\pm}{}_i{}^\mu \, \dd x^i \wedge t_{\pm}{}_\mu\,,
    \qquad \text{and} \qquad
    \Pi^{(n)} := \tfrac12 \Pi^{(n)\alpha\beta} \, t_\alpha \wedge t_\beta = \Pi^{(n)}_{+-}{}^{\mu\nu} \, t_+{}_\mu \wedge t_-{}_\nu\,.
\end{equation}
The last step uses \eqref{eq:PiAsym}. The chiral components $\Pi^{(n)}_{\pm\pm}{}^{\mu\nu}$ are symmetric and therefore drop out. They follow from the mixed ones by \eqref{eq:pichiral}. All sums over Greek indices are performed with left-heavy trees, and their multiplicities, introduced in section~\ref{sec:indextrees}, are already included in the coefficients. As in appendix~\ref{sec:alpha3action}, all quantities depend on $\widetilde{H}_{ijk}$, which absorbs the only contribution with $\rank(\mu)=2$ at this order, $A^{(3)}_{\pm}{}_{i\la jk\ra}$. Derivatives are written in the notation of \eqref{eq:underline}. With these conventions we have
\begin{align}\label{eq:Aminusexplicit}
    A^{(2)}_- = {}& \sqrt{2} \Rm_{iljk}\, \dd x^i \wedge t_{-}{}^{\la\la j k\ra l\ra}\,, \\
    A^{(3)}_- = {}& 2 \Big( \Rm_{lmjk;i} + \Rm_{iljk;m} + \Ht_{imp} \Rm_{l}{}^{p}{}_{jk} \Big)\, \dd x^i \wedge t_{-}{}^{\la\la\la j k\ra l\ra m\ra}\,, \\
    A^{(4)}_- = {}& \tfrac{\sqrt{2}}{4} \Big( 2 a \Rm_{ijpq} \Rm_{kl}{}^{pq} - b \Rp_{ilpq} \Rp_{jk}{}^{pq} \Big)\, \dd x^i \wedge t_{-}{}^{\la\la j k\ra l\ra} \nn\\
    & + 2\sqrt{2} \Big( \Rm_{lnjk;mi} + \Rm_{lmjk;in} + \Rm_{iljk;mn} - \Rm_{lmjk;ni} \nn\\
    & \qquad + \Rm_{lpjk} \Ht_{mn}{}^{p}{}_{;i} + \Rm_{lpjk} \Ht_{im}{}^{p}{}_{;n} + \Ht_{imp} \Rm_{l}{}^{p}{}_{jk;n} + \Ht_{inp} \Rm_{l}{}^{p}{}_{jk;m} \nn\\
    & \qquad + \Ht_{mnp} \Rm_{l}{}^{p}{}_{jk;i} - \Ht_{inp} \Rm_{lmjk}{}^{;p} + 2 \Rm_{iljp} \Rm_{mnk}{}^{p} \nn\\
    & \qquad + 2 \Rm_{imjp} \Rm_{lnk}{}^{p} + \Rm_{imlp} \Rm_{n}{}^{p}{}_{jk} + \Rm_{ipjk} \Rm_{mnl}{}^{p} \nn\\
    & \qquad + \Ht_{inp} \Ht_{m}{}^{p}{}_{q} \Rm_{l}{}^{q}{}_{jk} \Big)\, \dd x^i \wedge t_{-}{}^{\la\la\la\la j k\ra l\ra m\ra n\ra} \nn\\
    & - \sqrt{2} \Rm_{ipjk} \Rm_{n}{}^{p}{}_{lm}\, \dd x^i \wedge t_{-}{}^{\la\la\la j k\ra\la l m\ra\ra n\ra}\,.
\end{align}
To obtain the components $A^{(n)}_+$ we can use the parity flip \eqref{eq:mirror}: One applies it to \eqref{eq:Aminusexplicit} and replaces the generators according to $t_-{}^\mu \rightarrow (-1)^{\rank(\mu) + 1} t_+{}^\mu$. Up to $n=4$, there is only one exception. For the component of $A^{(4)}_+$ with $\rank(\mu)=3$, this rule holds only up to the Bianchi identity of $\widetilde{H}_{ijk}$, because we fixed $\Pi_{-+}$ by \eqref{eq:PiAsym}. Its explicit form is
\begin{equation}\label{eq:Aplusexplicit}
    A^{(4)}_+ = \tfrac{\sqrt{2}}{4} \Big( 2 b \Rp_{ijpq} \Rp_{kl}{}^{pq} - a \Rm_{ilpq} \Rp[pq]{}_{jk} \Big)\, \dd x^i \wedge t_{+}{}^{\la\la j k\ra l\ra} + \dots\,,
\end{equation}
where the dots denote the components with $\rank(\mu)=5$, for which the rule applies.

For the mixed components of $\Pi^{\mu\nu}$, we find
\begin{align}\label{eq:Piexplicit}
    \Pi^{(2)} = {}& \tfrac{1}{2} \Rp_{klij}\, t_{+}{}^{\la i j\ra} \wedge t_{-}{}^{\la k l\ra}\,, \\
    \Pi^{(3)} = {}& \tfrac1{\sqrt{2}} \Rp_{kl\ul{ij};m}\, t_{+}{}^{\la i j\ra} \wedge t_{-}{}^{\la\la k l\ra m\ra} \nn\\
    & + \tfrac1{\sqrt{2}} \Big( 2 \Rp_{\ul{mkij};l} + \Ht_{lmp} \Rp_{k}{}^{p}{}_{ij} \Big)\, t_{+}{}^{\la\la i j\ra k\ra} \wedge t_{-}{}^{\la l m\ra}\,, \\
    \Pi^{(4)} = {}& - \tfrac{1}{8} \Big( 2 b \Rp_{kipq} \Rp_{lj}{}^{pq} + a \Rm_{klpq} \Rp[pq]{}_{ij} \Big)\, t_{+}{}^{\la i j\ra} \wedge t_{-}{}^{\la k l\ra} \nn\\
    & + \Big( \Rp_{kl\ul{ij};mn} + \Rm_{npkl} \Rp_{m}{}^{p}{}_{ij} - 2 \Rm_{mnkp} \Rp_{l}{}^{p}{}_{ij} \Big)\, t_{+}{}^{\la i j\ra} \wedge t_{-}{}^{\la\la\la k l\ra m\ra n\ra} \nn\\
    & - \tfrac{1}{2} \Rp_{klip} \Rp_{mnj}{}^{p}\, t_{+}{}^{\la i j\ra} \wedge t_{-}{}^{\la\la k l\ra\la m n\ra\ra} \nn\\
    & + \Big( 2 \Rp_{\ul{mkij};\ul{l}n} + 2 \Ht_{lnp} \Rp_{\ul{mkij}}{}^{;p} + 2 \Ht_{lnp} \Rp_{\ul{k}}{}^{\ul{p}}{}_{\ul{ij};m} \nn\\
    & \qquad + \Rp_{kpij} \Ht_{\ul{lm}}{}^{\ul{p}}{}_{;n} + \Ht_{lmp} \Rp_{\ul{k}}{}^{\ul{p}}{}_{\ul{ij};n} + 2 \Rp_{lmip} \Rp_{nkj}{}^{p} \nn\\
    & \qquad - \Rp_{lmkp} \Rp_{n}{}^{p}{}_{ij} - 2 \Ht_{lnp} \Ht_{m}{}^{p}{}_{q} \Rp_{k}{}^{q}{}_{ij} \Big)\, t_{+}{}^{\la\la i j\ra k\ra} \wedge t_{-}{}^{\la\la l m\ra n\ra} \nn\\
    & + \Big( - 2 \Rp_{\ul{nkij};\ul{l}m} - 2 \Rp_{\ul{klij};\ul{n}m} + 2 \Rp_{kpij} \Ht_{\ul{nl}}{}^{\ul{p}}{}_{;m} + \Ht_{mnp} \Rp_{\ul{klij}}{}^{;p} \nn\\
    & \qquad - 2 \Ht_{mlp} \Rp_{\ul{k}}{}^{\ul{p}}{}_{\ul{ij};n} - \Ht_{mnp} \Rp_{\ul{k}}{}^{\ul{p}}{}_{\ul{ij};l} + 2 \Rp_{mlkp} \Rp_{n}{}^{p}{}_{ij} \nn\\
    & \qquad - 4 \Rp_{mkip} \Rp_{nlj}{}^{p} + \Ht_{mnp} \Ht_{l}{}^{p}{}_{q} \Rp_{k}{}^{q}{}_{ij} \Big)\, t_{+}{}^{\la\la\la i j\ra k\ra l\ra} \wedge t_{-}{}^{\la m n\ra} \nn\\
    & - \tfrac{1}{2} \Rp_{mpij} \Rp_{n}{}^{p}{}_{kl}\, t_{+}{}^{\la\la i j\ra\la k l\ra\ra} \wedge t_{-}{}^{\la m n\ra}\,.
\end{align}

\section{Action at order \texorpdfstring{$\alpha'^3$}{α'3}}\label{sec:alpha3action}
Here we present the eight-derivative Lagrangian as it results from \eqref{eq:expandedL} before any field redefinitions or integrations by parts are performed. We restrict the discussion to the $91$ terms at the order $a^3$ and the $50$ terms at the order $a^2 b$. As in \eqref{eq:L6explicit}, all quantities depend on $\widetilde{H}_{ijk}$, and derivatives are written in the notation of \eqref{eq:underline}. The expansion of $\widetilde{H}_{ijk}$ follows from the recursion \eqref{eq:HtildeExpanded}. Up to the required order, it is given in \eqref{eq:HtildeBdR}, \eqref{eq:HtildeBos}, and \eqref{eq:HtildeGarousi} for the three cases we compare with in section~\ref{sec:comparison}. The dots denote the terms at the orders $a b^2$ and $b^3$, which follow from the parity flip \eqref{eq:mirror}. Notice that for $a b^2$ this is true up to Bianchi identities, integration by parts, and field redefinitions. For further use in computer algebra systems, the expressions in this and the previous appendix are contained in the separate files \texttt{alpha3action.tex} and \texttt{auxfields.tex} of the arXiv source. In total, we find
\begin{align}\label{eq:L8explicit}
    \Lc^{(8)} = {}& a^3 \Bigl( \tfrac{1}{32} \Rm_{ijkl} \Rm[i]{}_{mnp} \Rm[j]{}_{q}{}^{np} \Rm[mqkl] \nn\\
    & \quad - \tfrac{1}{64} \Rm_{ijkl} \Rm[i]{}_{m}{}^{kl} \Rm[j]{}_{npq} \Rm[mnpq] - \tfrac{1}{64} \Rm_{ijkl} \Rm[ij]{}_{mn} \Rm_{pq}{}^{kl} \Rm[pqmn] \nn\\
    & \quad - \tfrac{3}{16} \Rm_{ijkl} \Rm[ik]{}_{mn} \Rm[j]{}_{p}{}^{l}{}_{q} \Rm[pqmn] - \tfrac{1}{8} \Rm_{ijkl} \Rm[ijk]{}_{m} \Rm_{np}{}^{l}{}_{q} \Rm[npmq] \nn\\
    & \quad - \tfrac{1}{4} \Rm_{ijkl} \Rm[i]{}_{m}{}^{k}{}_{n} \Rm[jn]{}_{pq} \Rm[lmpq] + \tfrac{1}{8} \Rm_{ijkl} \Rm[ij]{}_{mn} \Rm_{pq}{}^{km} \Rm[pqln] \nn\\
    & \quad - \tfrac{3}{8} \Rm_{ijkl} \Rm[i]{}_{m}{}^{k}{}_{n} \Rm[j]{}_{p}{}^{l}{}_{q} \Rm[mpnq] + \tfrac{1}{4} \Rm_{ijkl} \Rm[ij]{}_{mn} \Rm[k]{}_{p}{}^{m}{}_{q} \Rm[lpnq] \nn\\
    & \quad + \tfrac{3}{8} \Rm_{ijkl} \Rm[i]{}_{m}{}^{k}{}_{n} \Rm[j]{}_{p}{}^{n}{}_{q} \Rm[mplq] - \tfrac{1}{8} \Rm_{ijkl} \Rm[ik]{}_{mn} \Rm[jm]{}_{pq} \Rm[lnpq] \nn\\
    & \quad - \tfrac{1}{16} \Rm_{ijkl} \Rm[ijk]{}_{m} \Rm[l]{}_{npq} \Rm[mnpq] + \tfrac{1}{8} \Ht_{ijk} \Ht^{ij}{}_{l} \Rm[k]{}_{mnp} \Rm[ln]{}_{qr} \Rm[mpqr] \nn\\
    & \quad + \tfrac{1}{4} \Ht_{ijk} \Ht^{ij}{}_{l} \Rm[k]{}_{mnp} \Rm[l]{}_{q}{}^{n}{}_{r} \Rm[mqpr] + \tfrac{9}{8} \Ht_{ijk} \Ht^{i}{}_{lm} \Rm[jl]{}_{np} \Rm[k]{}_{q}{}^{n}{}_{r} \Rm[mqpr] \nn\\
    & \quad + \tfrac{1}{32} \Ht_{ijk} \Ht_{lmn} \Rm[ijlm] \Rm[k]{}_{pqr} \Rm[npqr] + \tfrac{1}{16} \Ht_{ijk} \Ht^{i}{}_{lm} \Rm[jkl]{}_{n} \Rm[m]{}_{pqr} \Rm[npqr] \nn\\
    & \quad + \tfrac{9}{16} \Ht_{ijk} \Ht^{i}{}_{lm} \Rm[jl]{}_{np} \Rm[kn]{}_{qr} \Rm[mpqr] + \tfrac{1}{16} \Ht_{ijk} \Ht_{lmn} \Rm[iljm] \Rm[k]{}_{pqr} \Rm[npqr] \nn\\
    & \quad + \tfrac{1}{16} \Ht_{ijk} \Rm[ij]{}_{lm} \Rm[l]{}_{npq} \Rm[knpq;m] - \tfrac{5}{8} \Ht_{ijk} \Rm[i]{}_{lmn} \Rm[jm]{}_{pq} \Rm[knpq;l] \nn\\
    & \quad - \tfrac{1}{16} \Ht_{ijk} \Rm[ij]{}_{lm} \Rm[l]{}_{npq} \Rm[mnpq;k] - \tfrac{5}{4} \Ht_{ijk} \Rm[i]{}_{lmn} \Rm[j]{}_{p}{}^{m}{}_{q} \Rm[kpnq;l] \nn\\
    & \quad - \tfrac{3}{16} \Ht_{ijk} \Rm[i]{}_{lmn} \Rm[lm]{}_{pq} \Rm[knpq;j] + \tfrac{1}{4} \Ht_{ijk} \Rm[i]{}_{lmn} \Rm[l]{}_{p}{}^{m}{}_{q} \Rm[jknq;p] \nn\\
    & \quad + \tfrac{1}{16} \Ht_{ijk} \Rm[i]{}_{lmn} \Rm_{pq}{}^{mn} \Rm[kplq;j] + \tfrac{1}{16} \Ht_{ijk} \Rm[i]{}_{l}{}^{j}{}_{m} \Rm[k]{}_{npq} \Rm[mnpq;l] \nn\\
    & \quad + \tfrac{9}{16} \Ht_{ijk} \Rm[i]{}_{lmn} \Rm[jm]{}_{pq} \Rm[lnpq;k] + \tfrac{1}{8} \Ht_{ijk} \Rm[ij]{}_{lm} \Rm[l]{}_{npq} \Rm[kmpq;n] \nn\\
    & \quad - \tfrac{1}{2} \Ht_{ijk} \Rm[i]{}_{lmn} \Rm[l]{}_{p}{}^{m}{}_{q} \Rm[kpnq;j] - \tfrac{1}{32} \Ht_{ijk} \Rm[i]{}_{lmn} \Rm_{pq}{}^{jk} \Rm[lqmn;p] \nn\\
    & \quad + \tfrac{1}{16} \Ht_{ijk} \Rm[ij]{}_{lm} \Rm[k]{}_{npq} \Rm[mnpq;l] - \tfrac{1}{8} \Ht_{ijk} \Rm[i]{}_{l}{}^{j}{}_{m} \Rm[k]{}_{npq} \Rm[lnpq;m] \nn\\
    & \quad - \tfrac{1}{16} \Ht_{ijk} \Rm[i]{}_{l}{}^{j}{}_{m} \Rm[m]{}_{npq} \Rm[knpq;l] - \tfrac{1}{8} \Ht_{ijk} \Rm[i]{}_{lmn} \Rm_{pq}{}^{mn} \Rm[jklq;p] \nn\\
    & \quad - \tfrac{1}{4} \Ht_{ijk} \Rm[ij]{}_{lm} \Rm_{np}{}^{l}{}_{q} \Rm[kpmq;n] - \tfrac{1}{32} \Ht_{ijk} \Rm_{lm}{}^{ij} \Rm[l]{}_{npq} \Rm[knpq;m] \nn\\
    & \quad - \tfrac{1}{32} \Rm_{ijkl} \Rm[i]{}_{m}{}^{kl} \Rm[j]{}_{npq} \Ht^{mpq;n} - \tfrac{1}{4} \Rm_{ijkl} \Rm[i]{}_{m}{}^{k}{}_{n} \Rm_{pq}{}^{ln} \Ht^{mpq;j} \nn\\
    & \quad - \tfrac{1}{8} \Rm_{ijkl} \Rm[k]{}_{mnp} \Rm[l]{}_{q}{}^{np} \Ht^{ijq;m} - \tfrac{1}{16} \Rm_{ijkl} \Rm[i]{}_{m}{}^{kl} \Rm_{np}{}^{j}{}_{q} \Ht^{mpq;n} \nn\\
    & \quad - \tfrac{1}{8} \Rm_{ijkl} \Rm[k]{}_{mnp} \Rm[l]{}_{q}{}^{np} \Ht^{jmq;i} - \tfrac{1}{4} \Rm_{ijkl} \Rm[i]{}_{m}{}^{k}{}_{n} \Rm_{pq}{}^{ln} \Ht^{jmq;p} \nn\\
    & \quad - \tfrac{1}{2} \Rm_{ijkl} \Rm_{mn}{}^{k}{}_{p}{}^{;i} \Rm[jnlp;m] + \tfrac{3}{8} \Rm_{ijkl} \Rm_{mn}{}^{k}{}_{p}{}^{;i} \Rm[mnlp;j] \nn\\
    & \quad + \tfrac{3}{16} \Rm_{ijkl} \Rm[k]{}_{mnp}{}^{;i} \Rm[lmnp;j] + \tfrac{3}{8} \Rm_{ijkl} \Rm[k]{}_{mnp}{}^{;i} \Rm[jlnp;m] \nn\\
    & \quad + \tfrac{1}{16} \Rm_{ijkl} \Rm[i]{}_{mnp}{}^{;k} \Rm[jmnp;l] - \tfrac{1}{16} \Rm_{ijkl} \Rm[k]{}_{mnp}{}^{;i} \Rm[jmnp;l] \nn\\
    & \quad + \tfrac{5}{8} \Rm_{ijkl} \Rm[i]{}_{n}{}^{k}{}_{p;m} \Rm[jnlp;m] + \tfrac{1}{8} \Rm_{ijkl} \Rm[i]{}_{n}{}^{j}{}_{p;m} \Rm[npkl;m] \nn\\
    & \quad + \tfrac{3}{16} \Rm_{ijkl} \Rm[ik]{}_{np;m} \Rm[jlnp;m] + \tfrac{1}{16} \Rm_{ijkl} \Rm[j]{}_{mnp}{}^{;i} \Rm[lmnp;k] \nn\\
    & \quad + \tfrac{1}{8} \Rm_{ijkl} \Rm_{mn}{}^{j}{}_{p}{}^{;i} \Rm[npkl;m] - \tfrac{1}{4} \Rm_{ijkl} \Rm_{mn}{}^{k}{}_{p} \Rm[jnlp;mi] \nn\\
    & \quad - \tfrac{1}{4} \Rm_{ijkl} \Rm_{mn}{}^{k}{}_{p} \Rm[mnlp;ji] + \tfrac{1}{16} \Rm_{ijkl} \Rm[k]{}_{mnp} \Rm[jmnp;li] \nn\\
    & \quad - \tfrac{1}{16} \Rm_{ijkl} \Rm[i]{}_{mnp} \Rm[lmnp;kj] - \tfrac{3}{16} \Rm_{ijkl} \Rm[k]{}_{mnp} \Rm[lmnp;ji] \nn\\
    & \quad + \tfrac{1}{4} \Rm_{ijkl} \Rm[k]{}_{mnp} \Rm[jlnp;im] - \tfrac{1}{8} \Rm_{ijkl} \Rm[k]{}_{mnp} \Rm[jlnp;mi] \nn\\
    & \quad - \tfrac{1}{16} \Ht_{ijk} \Ht^{ij}{}_{l} \Ht^{k}{}_{mn} \Ht^{lm}{}_{p} \Rm[n]{}_{qrs} \Rm[pqrs] + \tfrac{1}{8} \Ht_{ijk} \Ht^{ij}{}_{l} \Ht^{k}{}_{mn} \Rm[m]{}_{pqr} \Rm[npqr;l] \nn\\
    & \quad - \tfrac{1}{8} \Ht_{ijk} \Ht^{ij}{}_{l} \Ht^{k}{}_{mn} \Rm[m]{}_{pqr} \Rm[lpqr;n] - \tfrac{3}{16} \Ht_{ijk} \Ht^{i}{}_{lm} \Ht^{jl}{}_{n} \Rm[k]{}_{pqr} \Rm[npqr;m] \nn\\
    & \quad + \tfrac{3}{16} \Ht_{ijk} \Ht^{i}{}_{lm} \Rm[j]{}_{npq} \Rm[n]{}_{r}{}^{pq} \Ht^{kmr;l} + \tfrac{1}{8} \Ht_{ijk} \Ht^{ij}{}_{l} \Rm_{mnpq}{}^{;k} \Rm[lnpq;m] \nn\\
    & \quad - \tfrac{3}{16} \Ht_{ijk} \Ht^{i}{}_{lm} \Rm[l]{}_{npq}{}^{;j} \Rm[mnpq;k] - \tfrac{1}{16} \Ht_{ijk} \Ht^{ij}{}_{l} \Rm_{mnpq}{}^{;k} \Rm[mnpq;l] \nn\\
    & \quad - \tfrac{1}{8} \Ht_{ijk} \Ht^{ij}{}_{l} \Rm[k]{}_{npq;m} \Rm[lnpq;m] + \tfrac{1}{8} \Ht_{ijk} \Ht^{i}{}_{lm} \Rm[l]{}_{npq}{}^{;j} \Rm[knpq;m] \nn\\
    & \quad - \tfrac{1}{16} \Ht_{ijk} \Rm_{lmnp} \Ht^{jl}{}_{q}{}^{;i} \Rm[kmnp;q] - \tfrac{1}{8} \Ht_{ijk} \Rm_{lmnp} \Ht^{ijl}{}_{;q} \Rm[kmnp;q] \nn\\
    & \quad - \tfrac{3}{16} \Ht_{ijk} \Rm_{lmnp} \Ht^{jl}{}_{q}{}^{;i} \Rm[mqnp;k] - \tfrac{1}{16} \Rm_{ijkl} \Rm[i]{}_{m}{}^{kl} \Ht^{j}{}_{pq;n} \Ht^{mpq;n} \nn\\
    & \quad + \tfrac{1}{16} \Rm_{ijkl} \Rm[i]{}_{m}{}^{kl} \Ht^{j}{}_{pq;n} \Ht^{mnq;p} + \tfrac{3}{16} \Ht_{ijk} \Ht^{i}{}_{lm} \Rm[j]{}_{npq} \Rm[knpq;ml] \nn\\
    & \quad - \tfrac{3}{16} \Ht_{ijk} \Ht^{i}{}_{lm} \Rm[j]{}_{npq} \Rm[mnpq;kl] + \tfrac{1}{16} \Ht_{ijk} \Rm[i]{}_{mnp;l} \Rm[lmnp;kj] \nn\\
    & \quad - \tfrac{1}{4} \Ht_{ijk} \Rm[i]{}_{mnp;l} \Rm[kmnp;jl] - \tfrac{3}{16} \Ht_{ijk} \Rm_{lmnp}{}^{;i} \Rm[lmnp;kj] \nn\\
    & \quad - \tfrac{1}{16} \Ht_{ijk} \Rm[i]{}_{mnp;l} \Rm[kmnp;lj] + \tfrac{3}{16} \Ht_{ijk} \Rm_{lmnp}{}^{;i} \Rm[kmnp;lj] \nn\\
    & \quad - \tfrac{1}{8} \Rm_{ijkl} \Ht^{i}{}_{np;m} \Rm[jpkl;mn] + \tfrac{1}{4} \Rm_{ijkl} \Ht^{i}{}_{np;m} \Rm[jpkl;nm] \nn\\
    & \quad + \tfrac{1}{8} \Rm_{ijkl} \Ht^{i}{}_{np;m} \Rm[jmkl;pn] - \tfrac{1}{8} \Rm_{klmn;ji} \Rm[ilmn;kj] - \tfrac{1}{8} \Rm_{klmn;ji} \Rm[klmn;ji] \nn\\
    & \quad + \tfrac{1}{8} \Rm_{klmn;ji} \Rm[jlmn;ki] + \tfrac{1}{16} \Rm_{klmn;ji} \Rm[klmn;ij] + \tfrac{1}{16} \Rm_{klmn;ji} \Rm[ilmn;jk] \Bigr) \nn\\
    & + a^2 b \Bigl( - \tfrac{1}{16} \Rm_{ijkl} \Rm[ijk]{}_{m} \Rp[l]{}_{npq} \Rp[mnpq] \nn\\
    & \quad + \tfrac{1}{16} \Rm_{ijkl} \Rm[ij]{}_{mn} \Rp[km]{}_{pq} \Rp[lnpq] - \tfrac{1}{32} \Rm_{ijkl} \Rm[kl]{}_{mn} \Rp[ij]{}_{pq} \Rp[mnpq] \nn\\
    & \quad - \tfrac{1}{16} \Rm_{ijkl} \Rm_{mn}{}^{kl} \Rp[im]{}_{pq} \Rp[jnpq] - \tfrac{1}{16} \Rm_{ijkl} \Rm[ik]{}_{mn} \Rp[jl]{}_{pq} \Rp[mnpq] \nn\\
    & \quad - \tfrac{1}{8} \Rm_{ijkl} \Rm[i]{}_{m}{}^{k}{}_{n} \Rp[jm]{}_{pq} \Rp[lnpq] - \tfrac{1}{64} \Rm_{ijkl} \Rm[ij]{}_{mn} \Rp[kl]{}_{pq} \Rp[mnpq] \nn\\
    & \quad - \tfrac{1}{32} \Rm_{ijkl} \Rm[i]{}_{m}{}^{kl} \Rp[j]{}_{npq} \Rp[mnpq] - \tfrac{1}{8} \Rm_{ijkl} \Rp[ij]{}_{mn} \Rp[k]{}_{p}{}^{m}{}_{q} \Rp[lpnq] \nn\\
    & \quad - \tfrac{1}{8} \Rm_{ijkl} \Rp[i]{}_{mnp} \Rp[jmn]{}_{q} \Rp[klpq] + \tfrac{1}{64} \Rp_{ijkl} \Rp[ij]{}_{mn} \Rp_{pq}{}^{km} \Rp[pqln] \nn\\
    & \quad + \tfrac{1}{4} \Rp_{ijkl} \Rp[i]{}_{m}{}^{k}{}_{n} \Rp[j]{}_{p}{}^{n}{}_{q} \Rp[mplq] - \tfrac{1}{64} \Rp_{ijkl} \Rp[ijk]{}_{m} \Rp_{np}{}^{l}{}_{q} \Rp[npmq] \nn\\
    & \quad - \tfrac{1}{4} \Rp_{ijkl} \Rp[i]{}_{m}{}^{k}{}_{n} \Rp[j]{}_{p}{}^{l}{}_{q} \Rp[mpnq] + \tfrac{1}{16} \Ht_{ijk} \Ht^{i}{}_{lm} \Rm[j]{}_{npq} \Rm[n]{}_{r}{}^{pq} \Rp[lrkm] \nn\\
    & \quad + \tfrac{1}{16} \Ht_{ijk} \Ht_{lmn} \Rm[i]{}_{pqr} \Rm[lpqr] \Rp[jmkn] - \tfrac{1}{16} \Ht_{ijk} \Ht^{i}{}_{lm} \Rm[j]{}_{npq} \Rm[n]{}_{r}{}^{pq} \Rp[klmr] \nn\\
    & \quad + \tfrac{1}{16} \Ht_{ijk} \Ht^{ij}{}_{l} \Rm[k]{}_{mnp} \Rp[lm]{}_{qr} \Rp[npqr] + \tfrac{1}{16} \Ht_{ijk} \Rm_{lmnp} \Rp[ilj]{}_{q} \Rm[kmnp;q] \nn\\
    & \quad + \tfrac{1}{32} \Ht_{ijk} \Rm_{lmnp} \Rp[l]{}_{q}{}^{ij} \Rm[kmnp;q] + \tfrac{1}{32} \Ht_{ijk} \Rm[i]{}_{lmn} \Rp_{pq}{}^{jk} \Rm[lqmn;p] \nn\\
    & \quad - \tfrac{1}{16} \Ht_{ijk} \Rm_{lmnp} \Rp[i]{}_{q}{}^{jl} \Rm[mqnp;k] - \tfrac{1}{8} \Ht_{ijk} \Rm[i]{}_{lmn} \Rp[j]{}_{p}{}^{k}{}_{q} \Rm[lqmn;p] \nn\\
    & \quad + \tfrac{1}{16} \Ht_{ijk} \Rm[i]{}_{lmn} \Rp[j]{}_{p}{}^{k}{}_{q} \Rm[lpmn;q] + \tfrac{1}{16} \Ht_{ijk} \Rm_{lmnp} \Rp[ilj]{}_{q} \Rm[mqnp;k] \nn\\
    & \quad + \tfrac{3}{32} \Ht_{ijk} \Rm[i]{}_{lmn} \Rp[mn]{}_{pq} \Rp[kl\ul{pq};j] - \tfrac{1}{16} \Ht_{ijk} \Rm[i]{}_{lmn} \Rp[jk]{}_{pq} \Rp[mn\ul{pq};l] \nn\\
    & \quad + \tfrac{1}{16} \Ht_{ijk} \Rm[ij]{}_{lm} \Rp[l]{}_{npq} \Rp[mn\ul{pq};k] - \tfrac{3}{32} \Ht_{ijk} \Rm[i]{}_{lmn} \Rp[jl]{}_{pq} \Rp[mn\ul{pq};k] \nn\\
    & \quad + \tfrac{3}{32} \Ht_{ijk} \Rp[i]{}_{lmn} \Rp_{pq}{}^{mn} \Rm[klpq;j] + \tfrac{1}{16} \Rm_{ijkl} \Rm[i]{}_{m}{}^{kl} \Rp_{np}{}^{j}{}_{q} \Ht^{mpq;n} \nn\\
    & \quad + \tfrac{1}{32} \Rm_{ijkl} \Rm[i]{}_{m}{}^{kl} \Rp[j]{}_{npq} \Ht^{mpq;n} + \tfrac{3}{16} \Rm_{ijkl} \Rp[k]{}_{m\ul{np}}{}^{;i} \Rp[lm\ul{np};j] \nn\\
    & \quad + \tfrac{1}{32} \Rm_{ijkl} \Rp[ij]{}_{\ul{np};m} \Rp[kl\ul{np};m] - \tfrac{1}{16} \Rm_{ijkl} \Rp[j]{}_{m\ul{np}}{}^{;i} \Rp[kl\ul{np};m] \nn\\
    & \quad + \tfrac{1}{16} \Rp_{ijkl} \Rm[k]{}_{mnp}{}^{;i} \Rm[lmnp;j] - \tfrac{1}{16} \Rp_{ijkl} \Rm[k]{}_{mnp}{}^{;i} \Rm[jmnp;l] \nn\\
    & \quad - \tfrac{1}{16} \Rp_{ijkl} \Rm[j]{}_{mnp}{}^{;i} \Rm[lmnp;k] + \tfrac{1}{16} \Rp_{ijkl} \Rm[ij]{}_{np;m} \Rp[np\ul{kl};m] \nn\\
    & \quad + \tfrac{3}{32} \Rp_{ijkl} \Rm_{np}{}^{ij}{}_{;m} \Rp[np\ul{kl};m] - \tfrac{1}{16} \Rp_{ijkl} \Rm_{np}{}^{ij}{}_{;m} \Rp[mp\ul{kl};n] \nn\\
    & \quad - \tfrac{1}{16} \Rp_{ijkl} \Rm[j]{}_{mnp}{}^{;i} \Rp[np\ul{kl};m] + \tfrac{1}{2} \Rp_{ijkl} \Rp[i]{}_{n}{}^{\ul{k}}{}_{\ul{p};m} \Rp[jn\ul{lp};m] \nn\\
    & \quad + \tfrac{1}{8} \Rp_{ijkl} \Rp_{mn}{}^{\ul{k}}{}_{\ul{p}}{}^{;i} \Rp[mn\ul{lp};j] + \tfrac{1}{16} \Rm_{ijkl} \Rp_{mn}{}^{i}{}_{p} \Rm[jnkl;pm] \nn\\
    & \quad - \tfrac{1}{16} \Rm_{ijkl} \Rp[i]{}_{mnp} \Rm[jpkl;nm] - \tfrac{1}{16} \Rm_{ijkl} \Rp_{mn}{}^{i}{}_{p} \Rm[jpkl;nm] \nn\\
    & \quad - \tfrac{1}{16} \Rm_{ijkl} \Rp[i]{}_{mnp} \Rp[kl\ul{np};mj] - \tfrac{1}{16} \Rm_{ijkl} \Rp[k]{}_{mnp} \Rp[lm\ul{np};ji] \nn\\
    & \quad - \tfrac{1}{32} \Rp_{kl\ul{mn};ji} \Rp[kl\ul{mn};ji] \Bigr) + \dots
\end{align}

\providecommand{\href}[2]{#2}\begingroup\raggedright\endgroup

\end{document}